\documentclass[11pt,a4paper]{article}
\usepackage[a4paper,margin=27mm,headheight=15pt]{geometry}
\usepackage[T1]{fontenc}
\usepackage[utf8]{inputenc}
\usepackage{amsmath,amssymb,amsthm,mathtools}
\IfFileExists{newtxtext.sty}{\usepackage{newtxtext,newtxmath}}{\usepackage{lmodern}}
\usepackage{microtype}
\usepackage{booktabs,array,longtable,enumitem}
\usepackage{fancyhdr}
\usepackage[hidelinks,pdfencoding=auto,psdextra]{hyperref}
\usepackage[nameinlink,noabbrev]{cleveref}
\hypersetup{pdftitle={Symmetric Noise Stability on the Hypercube: The Half-Order Conjecture},
            pdfauthor={Jun Chen, Shun Watanabe, and Lei Yu}}
\newcommand{\E}{\mathbb E}
\newcommand{\R}{\mathbb R}
\newcommand{\Pp}{\mathbb P}

\newcommand{\one}{\mathbf1}
\newcommand{\rhoStar}{\rho_{\mathrm{cert}}}

\newtheorem{theorem}{Theorem}
\newtheorem{lemma}{Lemma}
\newtheorem{proposition}{Proposition}
\newtheorem{corollary}{Corollary}
\theoremstyle{definition}

\newtheorem{conjecture}{Conjecture}
\theoremstyle{remark}

\allowdisplaybreaks[2]
\begin{document}
\title{Symmetric Noise Stability on the Hypercube: Order $1/2$}
\author{Jun Chen, Shun Watanabe, and Lei Yu\thanks{Authors are listed alphabetically.}\kern.45em\thanks{Jun Chen is with the Department of Electrical and Computer
Engineering, McMaster University, Hamilton, ON L8S 4K1, Canada (e-mail:
chenjun@mcmaster.ca).}\kern.45em\thanks{Shun Watanabe is with the Department of Electrical Engineering and Computer Science, Tokyo University of Agriculture and Technology, Koganei
184-8588, Japan (e-mail:
shunwata@cc.tuat.ac.jp).}\kern.45em\thanks{Lei Yu is with the School of Statistics and Data Science, LPMC, KLMDASR, and LEBPS, Nankai University, Tianjin 300071, China (e-mail:
leiyu@nankai.edu.cn).}
}
\date{}
\maketitle

\begin{abstract}
For balanced Boolean functions on the discrete hypercube, we study the conjecture 
that dictators maximize symmetric noise stability of order $1/2$.
We prove the conjecture for every correlation $0\le\rho\le1$.
For $\rho\le1971/2000$ we use a one-sided kernel induction and a semigroup estimate.
For $1971/2000\le\rho<1$ we track the costs of two reflected kernels
and bound their geometric mean by a single polynomial in the mean of the Boolean function.
A finite recursion initializes the bound, and four polynomial inequalities close the induction in all higher dimensions.
Upward transfer gives the symmetric stability inequality for every $1/2\le\alpha<1$.
\par
\end{abstract}


\section{Introduction}\label{sec:intro}
Let $X=(X_1,\dots,X_n)$ be uniformly distributed on $\{-1,1\}^n$. For $0\le\rho\le1$, let $Y$ be obtained from $X$ by independently flipping each coordinate with probability $p=(1-\rho)/2$. The Bonami--Beckner noise operator is
\[
 T_\rho u(x)=\E[u(Y)\mid X=x].
\]
If $f:\{-1,1\}^n\to\{0,1\}$ is balanced, write $g=2f-1$. The conditional probability of $f(Y)=1$ given $X=x$ is $T_\rho f(x)$. Set
\[
 J(u)=\sqrt{\frac{1+u}{2}}+\sqrt{\frac{1-u}{2}}.
\]
%\paragraph{Tsallis convention.}
For a moment parameter \(\alpha\ne1\), the symmetric $\alpha$-Tsallis function used in \cite{Yu} is
\[
 \Phi_\alpha^{\rm sym}(z)
 =\frac{z^\alpha+(1-z)^\alpha-1}{\alpha-1}.
\]
At \(\alpha=1/2\), this equals \(-2 (J(2z-1)-1)\). Maximizing the symmetric $1/2$-Tsallis stability $\E \Phi_{1/2}^{\rm sym}(T_\rho f)$ therefore means minimizing the  ``square-root functional''  $\E J(T_\rho g)$.

%The symmetric square-root functional is
%\[
% \mathcal R_\rho(f)=\E\bigl[\sqrt{T_\rho f}+\sqrt{1-T_\rho f}\bigr].
%\]
Our central problem is  
\begin{conjecture}[Symmetric $1/2$-stability \cite{Yu}]\label{conj:main}
For every balanced Boolean $f$ and every $\rho\in[0,1]$,
\begin{equation}\label{eq:target-main}
\E J(T_\rho g)\ge J(\rho).
\end{equation}
That is, a coordinate indicator $f(x)=\one_{\{x_i=1\}}$ or $f(x)=\one_{\{x_i=-1\}}$ (known as a dictator function) maximizes the symmetric $1/2$-stability.
\end{conjecture}
%For a coordinate indicator $f(x)=\one_{\{x_i=1\}}$ or $f(x)=\one_{\{x_i=-1\}}$ (known as a dictator function),  this equals $\sqrt{(1+\rho)/2}+\sqrt{(1-\rho)/2}$. 
The problem is a special case of the symmetric $\Phi$-stability program \cite{YuPhi}. It is related to, but distinct from, the Shannon-information extremum proposed by Courtade and Kumar \cite{CK}, the Tsallis-information extremum of order  in $(1,2)$ proposed by Li and M\'edard \cite{LiMedard}, as well as the Hellinger-information extremum  of Anantharam and collaborators \cite{ABCJN}. 
The Gaussian-profile approach of Chen and Nair \cite{CN}, and the sharp critical isoperimetric inequality of Durcik--Ivanisvili--Roos--Xie \cite{DIRX} provide complementary points of reference. 
The conjecture \ref{conj:main} strengthens or generalizes the balanced version of these conjectures. 
%In particular, the ordinary Hellinger bound is not by itself the same as the desired square-root comparison: the outer square root has the opposite convexity. This distinction is essential in what follows.

The dimension-induction component follows the local-to-product philosophy of Bobkov \cite{Bobkov}, with auxiliary profiles tailored to the square-root functional. Fourier conventions are as in \cite{ODonnell}; the Gaussian invariance theory \cite{MOO} gives related perspective but is not a premise of our certification. Recent manuscripts on the Shannon most-informative Boolean-function conjecture \cite{Chen,KT,MB,KramerSaglam,OpenAI2} concern a different entropy and do not directly imply our noise stability comparisons. 
%The results below separate the square-root correlation threshold, the all-noise power range, and the local square-root comparison. Each statement records its computational or external hypotheses.

Our first theorem resolves Conjecture~\ref{conj:main}. 
%Set
%\[
% \rhoStar=\frac{197}{200}=0.985.
%\]
\begin{theorem}[Symmetric half-order stability at every correlation]\label{thm:interval}
For every $n\ge1$, every balanced $g:\{-1,1\}^n\to\{-1,1\}$, and every $0\le\rho\le1$,
\begin{equation}\label{eq:result-interval}
 \E J(T_\rho g)\ge J(\rho).
\end{equation}
Each signed coordinate $g(x)=\pm x_i$ attains equality.
\end{theorem}
\par
%\begin{remark}
%The strengthened radius $1/10$ applies from $\rho=49/50$, not from $\rho=24/25$ as in the earlier one-percent neighborhood theorem. Since $\rhoStar>49/50$, \cref{thm:interval,thm:local} together give the qualitative square-root comparison for all $\rho\in[0,1]$ whenever $\delta(g)\le1/10$. This observation is a direct consequence of the two stated theorems and is not an additional independent theorem. The Hellinger theorem and its asymmetric mean-profile consequences are treated as explicitly declared external hypotheses, while the all-dimensional interval involves finite exact computations. 
%The upper endpoint for $\rho$ is $\frac{49}{50}=0.985$. 
%The same proof with slight modification reaches a larger endpoint, $0.9855$,
%and supplies the overlap needed by \cref{thm:exponent}; we retain the simpler
%endpoint $0.985$ in \cref{thm:interval}. The full square-root comparison for correlation above $0.9855$ remains open.
%\end{remark}

%A common scalar-to-product criterion, exact parameter rows, and a
%calibrated semigroup estimate prove the result; see
%\cref{sec:induction,sec:interval,app:pair,app:profiles}.
Put $\rhoStar=1971/2000=0.9855$.
Section~\ref{sec:interval} proves the half-order comparison for $0\le\rho\le\rhoStar$.
Above $\rhoStar$, we keep the same kernel form and change the induction hypothesis.
For an indicator of arbitrary mean we estimate the geometric mean of the normalized costs of $G(t)$ and $G(1-t)$.
At balance their arithmetic mean gives the desired square-root comparison.

In a concurrent work, Javanmard, Mirrokni and Woodruff~\cite{JMW} also prove the symmetric half-order conjecture and obtain the order-$9$ endpoint.
Their high-correlation argument also uses the geometric mean of the two costs.
Here the recursion estimates the difference between the two rescaled child costs
(Lemma~\ref{high:lem:split}) and uses a polynomial profile of degree $32$.

For comparison, we record a quantitative local estimate for a balanced Boolean $g$ at distance $\delta(g)\le1/10$ from a signed coordinate. Its separate proof is outside the scope of the present manuscript.
\par
\begin{equation}\label{eq:result-local}
 \E J(T_\rho g)-J(\rho)
 \ge\frac{\delta(g)}{1000}\sqrt{1-\rho^2},
 \qquad\frac{49}{50}\le\rho\le1,
\end{equation}
where the distance $\delta(g)$ from a signed dictator is defined by
\[
 \delta(g)=\min_{1\le i\le n,\,\sigma\in\{-1,1\}}\Pp(g(X)\ne\sigma X_i)
 =\frac{1-\max_i|\widehat g(\{i\})|}{2}.
\]

%Define the distance from a signed dictator by
%\[
% \delta(g)=\min_{1\le i\le n,\,\sigma\in\{-1,1\}}\Pp(g(X)\ne\sigma X_i)
% =\frac{1-\max_i|\widehat g(\{i\})|}{2}.
%\]
%\begin{theorem}[$1/2$-stability for $ \delta(g)\le 0.1$]\label{thm:local}
%%Under the asymmetric Hellinger profile hypotheses in \cref{sec:local}, 
%For every balanced Boolean $g$ with $\delta(g)\le1/10$,
%\begin{equation}\label{eq:result-local}
% \E J(T_\rho g)-J(\rho)
% \ge\frac{\delta(g)}{1000}\sqrt{1-\rho^2},
% \qquad\frac{49}{50}\le\rho\le1.
%\end{equation}
%%Neither monotonicity nor a bound on the ambient dimension is assumed.
%\end{theorem}

For the power comparison put
\[
 J_\alpha(u)=\left(\frac{1+u}{2}\right)^\alpha+
              \left(\frac{1-u}{2}\right)^\alpha.
\]
\begin{theorem}[Symmetric $\alpha$-stability for $1/2\le\alpha<1$]\label{thm:exponent}
%Assume the Hellinger inequality in \cref{ass:hellinger}; only its balanced
%case is needed here. 
For every balanced Boolean $g:\{-1,1\}^n\to\{-1,1\}$, every
$1/2\le\alpha<1$, and every $0\le\rho\le1$,
\begin{equation}\label{eq:result-exponent}
 \E J_\alpha(T_\rho g) \ge J_\alpha(\rho).
\end{equation}
%For $13/25<\alpha<1$ and $0<\rho<1$, equality holds exactly for dictators
%and their complements. No equality classification at $\alpha=13/25$ is asserted.
\end{theorem}
Theorem~\ref{thm:exponent} follows from Theorem~\ref{thm:interval} by upward transfer
\cite{BarnesOzgur,Yu}. For $13/25\le\alpha<1$, Section~\ref{sec:direct-power} also gives a direct proof using the Hellinger contraction inequality.

\paragraph{Proof structure.}
Section~\ref{sec:induction} gives the one-sided induction used in Section~\ref{sec:interval} for $\rho\le\rhoStar$.
Section~\ref{sec:high} proves the complementary range by a two-sided induction.
Section~\ref{sec:power052} treats the power comparison.
Appendix~\ref{app:repro} gives the verification commands for both parts of the half-order proof.
\par

\section{Notation and preliminary reductions}
\label{sec:prelim}
All cube expectations use normalized uniform measure. We use \(f=1_A\in\{0,1\}\) and \(g=2f-1\in\{-1,1\}\), and distinguish the crossover probability \(p=(1-\rho)/2\) from \(s=\sqrt{1-\rho^2}=2\sqrt{p(1-p)}\). Write \(q=1-p\).
Set
\begin{equation}\label{eq:F-def}
 F_\alpha(z)=z^\alpha+(1-z)^\alpha-1,\quad F=F_{1/2},\qquad
 c_s=F(p)=\sqrt{1+s}-1,
 \qquad C_*:=\sqrt2-1.
\end{equation}
Thus \(F(z)=F(1-z)\), \(F\ge0\), and \(F\) is strictly concave in the interior. Linearity and preservation of constants give
\begin{equation}\label{eq:normalization-identity}
 T_\rho g=2T_\rho f-1,\qquad
 J(T_\rho g)=\sqrt{T_\rho f}+\sqrt{1-T_\rho f},\qquad
 J(u)=\sqrt{1+H(u)},
\end{equation}
where 
\[
H(u)=\sqrt{1-u^2}.
\]
For a dictator \(f_d=1_{\{x_i=1\}}\), the two noise outputs are \(p,q\). Hence its raw square-root functional is \(\sqrt p+\sqrt q=1+c_s\). At $\rho=0$, balance gives $T_0 f=1/2$ and the comparison is an identity. At $\rho=1$, Booleanity makes both sides equal to $1$. Thus only interior correlations require proof.

\subsection{Fourier and semigroup conventions}
For \(S\subseteq[n]\), let \(\chi_S(x)=\prod_{i\in S}x_i\). Then
\[
 \widehat g(S)=\E g\chi_S,\qquad
 g=\sum_S\widehat g(S)\chi_S,\qquad
 T_\rho g=\sum_S\rho^{|S|}\widehat g(S)\chi_S.
\]
Write \(W_k(g)=\sum_{|S|=k}\widehat g(S)^2\). A balanced Boolean function satisfies
\begin{equation}\label{eq:fourier-basic}
 W_0=0,\quad \sum_{k\ge1}W_k=1,\quad
 \E[gT_\rho g]=\sum_{k\ge1}\rho^kW_k,\quad
 \E(T_\rho g)^2=\sum_{k\ge1}\rho^{2k}W_k\le\rho^2.
\end{equation}
Let \(E_i\) average coordinate \(i\), \(D_i=I-E_i\), and \(N=\sum_iD_i\). Then \(N\chi_S=|S|\chi_S\) and \(T_{e^{-t}}=e^{-tN}\). 
Since each $D_i$ is a self-adjoint projection,
\begin{equation}\label{eq:dirichlet}
 \E uNv=\sum_i\E[D_i u\,D_i v].
\end{equation}
On an edge with endpoint values \(u_\pm,v_\pm\), its conditional contribution is \((u_+-u_-)(v_+-v_-)/4\). These conventions agree with the  reference \cite{ODonnell}.

The pointwise sensitivity of a Boolean \(g\) is
\[
 S_g(x)=|\{i:g(x)\ne g(x^{(i)})\}|.
\]
Since \(D_i g=g\,1_{\{g(x)\ne g(x^{(i)})\}}\),
\begin{equation}\label{eq:sensitivity-moments}
 Ng=gS_g,\qquad
 \E S_g=\sum_k kW_k,\qquad
 \E S_g^2=\sum_k k^2W_k.
\end{equation}
%Also
%\begin{equation}\label{eq:dictator-distance}
% \delta(g)=\frac{1-\max_i|\widehat g(\{i\})|}{2}.
%\end{equation}

\subsection{Compression for concave objectives}
\begin{lemma}[Coordinate sorting]\label{lem:compression}
Let \(K:[-1,1]\to\R\) be continuous and concave. For any Boolean \(g\), there is an increasing Boolean \(g^\uparrow\) of the same mean such that
\[
 \E K(T_\rho g)\ge\E K(T_\rho g^\uparrow),\qquad 0\le\rho\le1.
\]
The analogous statement holds for concave functions on \([0,1]\) and indicator inputs.
\end{lemma}
\begin{proof}
The proof is from \cite{CK,LiMedard}. For one coordinate replace sections \(g_-,g_+\) by their pointwise minimum and maximum. After noise on the other coordinates, the average of the two section outputs is unchanged. Their half-difference changes in absolute value from \(|T_\rho(g_+-g_-)|/2\) to \(T_\rho|g_+-g_-|/2\), which is at least as large by positivity of the noise kernel. For fixed average \(a\), the function \(z\mapsto K(a+z)+K(a-z)\) is even and concave, hence nonincreasing for \(z\ge0\). Sorting therefore does not increase the objective. It preserves monotonicity already obtained in other coordinates, because pointwise minima and maxima of increasing functions are increasing. Sort each coordinate once.
\end{proof}

\section{A common entropy-kernel induction}\label{sec:induction}
%Our main method is the induction. However, the original entropy kernel $F$ or $F_\alpha$ is not a good choice for the induction method. To enlarge the range of $\rho$ for which the induction works, we need to choose a better kernel $G$ so that $G$ coincide 

For $1/2\le\alpha<1$ put $\gamma=(1-\alpha)/\alpha$. We use
\begin{equation}\label{eq:unified-kernel}
 G(t)=F_\alpha(t)\left[1+
 \frac{(2t-1)P(F_\alpha(t))}
 {P(F_\alpha(t))+F_\alpha(t)^\gamma N(F_\alpha(t))}\right],
 \qquad P(0)=1,\quad N(0)=d>0,
\end{equation}
where $N,P$ are functions remaining to be determined. 
Positive $N,P$ on the entropy range give $G>0$ in the interior,
$G(0)=G(1)=0$, $G'(0+)=d$, and
\begin{equation}\label{eq:ind-reflection}
 G(t)+G(1-t)=2F_\alpha(t).
\end{equation}
The exponent $\gamma$ gives the finite positive left slope because
$F_\alpha(t)\sim t^\alpha$. For $\alpha>1/2$, using $F_\alpha$ instead
of $F_\alpha^\gamma$ in the correction would give $G(t)=o(t)$,
incompatible with a nonzero nonnegative concave kernel. At $\alpha=1/2$
we take $P=1$, $N=\Lambda$. The one-sided argument below applies to each row in Section~\ref{sec:interval}. Section~\ref{sec:high} uses the same kernel form with a different induction hypothesis.

%\subsection{The common induction}\label{a52:sec:direct-induction}
Fix $0<p<1/2$ and put $\rho=1-2p$. Let $c,d>0$ and let
$G\ge0$ be continuous on $[0,1]$ with $G(0)=G(1)=0$.
In the applications $d=G'(0+)$, but the criterion below only uses $d$
as the positive normalization constant in the pair inequality.
For fixed $p$, choose $0\le\phi\le1$, $\eta,\kappa>0$ and a nonnegative
polynomial $B$. Set $k=2c/d$ and
\[
\begin{gathered}
 b_*(m)=\min\{3/8,9/16-|m|/2,1-|m|\},\\
 A=\frac{2B(m)-B(m+x)-B(m-x)}{2x^2},\quad
 C=\frac{B(m+x)-B(m-x)}{2x},
\end{gathered}
\]
using polynomial extensions at $x=0$.

\begin{proposition}[Common scalar-to-product criterion]\label{prop:induction}
Suppose the following four conditions hold.
For every $0\le u\le v\le1$, with $z=v-u$, let
\[
\begin{gathered}
 D=\frac{G(u+pz)+G(v-pz)-G(u)-G(v)}2,\\
 S=\phi G(v)+(1-\phi)G(u),\quad
 W=z-\frac{G(v)-G(u)}d.
\end{gathered}
\]
The pair, closure, base and gate conditions are respectively
\begin{align}
 D&\ge0,\qquad D(S+\eta D)\ge\kappa c^2W^2,
 \label{eq:ind-pair}\\
 A[B(m)+(2\phi-1)xC+(\eta-1)x^2A]
 &\le\kappa(1-kC)^2\quad(0\le x\le b_*(m)),
 \label{eq:ind-closure}\\
 \E G((1+T_\rho g)/2)&\ge cB(\E g)
 \quad\text{for increasing three-bit $g$},
 \label{eq:ind-base}\\
 1-\frac{\max(\phi,1-\phi)}\eta-k\sqrt{\frac\kappa\eta}&>0.
 \label{eq:ind-monotonicity}
\end{align}
Then the base inequality in \eqref{eq:ind-base} holds for every increasing Boolean sign $g$.
If $G$ is concave, it holds for every Boolean sign $g$.
\end{proposition}
Here increasing three-bit $g$ means that $g$ has at most three active
coordinates  and meanwhile is increasing. 

\begin{proof}
%An increasing sign function of mean $m$ with at least four active
%coordinates has an active coordinate of influence $0<x\le b_*(m)$.
%Indeed its smallest positive first Fourier coefficient is at most
%$\E[gZ]$, where $Z$ averages any four active signs. Rearrangement over
%its five levels, of weights $(1,4,6,4,1)/16$, bounds this correlation by
%$\min\{2a,a+1/16,3/8\}$, where $a=(1-|m|)/2$.
%The section means are $m\pm x$.
An increasing sign function of mean $m$ with at least four active
coordinates has an active coordinate of influence $0<x\le b_*(m)$.
To see this, choose four active coordinates $X_{i_1},\ldots,X_{i_4}$ and put
$Z=(X_{i_1}+\cdots+X_{i_4})/4$. Then $\E[gZ]$ is the average of the
four corresponding first Fourier coefficients, so the smallest positive
first Fourier coefficient among all active coordinates is at most $\E[gZ]$.
The variable $Z$ takes the five values $-1,-1/2,0,1/2,1$ with respective
probabilities $(1,4,6,4,1)/16$. At fixed mean $m$, rearrangement maximizes
$\E[gZ]$ by assigning $g=1$ to the largest values of $Z$ first. By symmetry
of the distribution of $Z$, it suffices to consider $m<0$. In this case, the resulting bound can be expressed using the
minority mass $a=(1-|m|)/2$ (at $1$): filling the level $Z=1$ gives $2a$; if
$a>1/16$, filling the level $Z=1/2$ next gives $a+1/16$; after all positive
levels are filled, the bound is $3/8$. Thus
$\E[gZ]\le\min\{2a,a+1/16,3/8\}=b_*(m)$.
For a coordinate attaining $\E[gX_i]=x$, the two sections $g_+,g_-$ have means
$m+x$ and $m-x$, since $m=(\E g_++\E g_-)/2$ and
$x=(\E g_+-\E g_-)/2$.

Induct on the number of active coordinates, splitting along this
coordinate. The noisy child probabilities $
u=\frac{1+T_\rho g_-}{2}, 
v=\frac{1+T_\rho g_+}{2},
$ satisfy $u\le v$ and
$\E(v-u)=x$. Write
\[
 y=\frac{\E G(v)}c,\quad t=\frac{\E G(u)}c,\quad
 e=\frac{\E D}c,\quad Q=\phi y+(1-\phi)t,\quad
 \xi=x-\frac{k}{2}(y-t).
\]
Equation \eqref{eq:ind-pair} gives $
\sqrt{\kappa}\,c\,|W|
\le \sqrt D\,\sqrt{S+\eta D}.
$
Taking expectation and applying Cauchy--Schwarz give 
$e(Q+\eta e)\ge\kappa\xi^2$. 
The decomposition gives
\[
\frac1c\,\mathbb E\,G\!\left(\frac{1+T_\rho g}{2}\right)
=\frac{y+t}{2}+e.
\]
Since \(e\ge0\), \(Q\ge0\), and \(e(Q+\eta e)\ge\kappa\xi^2\), we have
\[
e\ge \frac{\sqrt{Q^2+4\eta\kappa\xi^2}-Q}{2\eta}.
\]
Substituting this lower bound for \(e\) yields 
%Hence the normalized parent expectation
%$
%\frac1c\,\mathbb E\,G\!\left(\frac{1+T_\rho g}{2}\right)
%$
%is at least
\begin{equation}\label{eq:ind-root}
 \frac1c\,\mathbb E\,G\!\left(\frac{1+T_\rho g}{2}\right)\ge R_x(y,t):=\frac{y+t}{2}
 +\frac{\sqrt{Q^2+4\eta\kappa\xi^2}-Q}{2\eta}.
\end{equation}
Each partial derivative of $R_x$ is at least half the positive quantity in
\eqref{eq:ind-monotonicity}; continuity handles the boundary. Substitute
the inductive bounds $y\ge B(m+x)$, $t\ge B(m-x)$.
Their average is $B(m)-x^2A$, while
$Q=B(m)-x^2A+(2\phi-1)xC$ and $\xi=x(1-kC)$.
For $A\le0$ the average suffices; for $A>0$,
\eqref{eq:ind-closure} says exactly that the nonnegative root correction
in \eqref{eq:ind-root} is at least $x^2A$, since $Q\ge0$.
This closes the induction. 
If $G$ is concave, apply the indicator-input version of
\cref{lem:compression} to $f=(1+g)/2$. It gives an increasing
$f^\uparrow$ with $\E f^\uparrow=\E f$ and
$\E G(T_\rho f)\ge\E G(T_\rho f^\uparrow)$. The inequality for
increasing inputs therefore implies it for arbitrary Boolean $g$.
%If $G$ is concave, \cref{lem:compression}
%removes monotonicity.
\end{proof}

\begin{corollary}[Symmetric entropy comparison]\label{cor:ind-symmetry}
Suppose the assumptions in \cref{prop:induction}. In addition, suppose $F$ is concave and symmetric on $[0,1]$,
$G(t)+G(1-t)=2F(t)$, $c=F(p)$ and $B(0)=1$.
Then every balanced Boolean $f$ satisfies $\E F(T_\rho f)\ge F(p)$.
\end{corollary}
\begin{proof}
For increasing balanced $g=2f-1$, apply \cref{prop:induction} to $g$
and its increasing dual $-g(-\cdot)$, and average. The reflection
identity gives the conclusion. Concavity of $F$ and
\cref{lem:compression} remove monotonicity.
\end{proof}

\section{The half-order comparison up to the transition}\label{sec:interval}
For $\alpha=1/2$ write $F=F_{1/2}$, $c=F(p)=\sqrt{1+s}-1$ and
$s=2\sqrt{p(1-p)}$. Every kernel used here has the single form
\begin{equation}\label{eq:ind-G}
 G(t)=F(t)\left[1+\frac{2t-1}{1+F(t)\Lambda(F(t))}\right],
 \qquad d=\Lambda(0).
\end{equation}
The four polynomial choices, named kernel families I--IV,  are
\begin{align}
 \Lambda_{\mathrm I}(x)&=(26-7x+4x^2+31x^3+18x^4+3x^5)/20,\nonumber\\
 \Lambda_{\mathrm {II}}(x)&=(660-146x-44x^2+529x^3+324x^4+54x^5)/500,\nonumber\\
 \Lambda_{\mathrm {III}}(x)&=(132612675-47653920x+53479214x^2
                         +102660617x^3)/10^8,\label{eq:half-kernels}\\
 \Lambda_{\mathrm {IV}}(x)&=1.32889710-1.02325943x+3.03035249x^2
       +0.80706624x^3\nonumber\\[-2pt]
 &\hspace{18mm}-9.25961996x^4-8.97492640x^5+35.00400827x^6.\nonumber
\end{align}
All decimals in this paper are exact. 
%The first two are the original kernels
%expressed solely in the entropy variable: the identity
%\[
% H(2t-1)=F(t)(F(t)+2),\qquad
% \Lambda(x)=(x+2)\lambda(x(x+2))
%\]
%converts their quadratic $\lambda$ to the displayed degree-five $\Lambda$.
%Thus the change of variables preserves the original certificates exactly.
In all four cases $\Lambda>0$ on $[0,\sqrt2-1]$; for IV, Bernstein
coefficients on $[0,5/12]$ give
$\Lambda_{\mathrm {IV}}-1\ge1916794877/8640000000>1/5$.

\begin{lemma}[One certified interface for all square-root bands]\label{lem:ind-scalar}
Every complete row of Table~\ref{tab:all-intervals} 
satisfies the hypotheses of Proposition~\ref{prop:induction}, with
\begin{equation}\label{eq:half-normalization}
 d=\Lambda(0),\qquad k=2c/d,\qquad
 \kappa=\mu s^2/c^2=\mu(1+\sqrt{1+s})^2.
\end{equation}
The profile \(B\) associated with each row is normalized by \(B(0)=1\) and specified explicitly in \cref{app:profiles}.
\end{lemma}
\begin{proof}
Appendix~\ref{app:pair} gives a common pair normalization and a
profile/base verification procedure. The certificate requirements for
Families I--II are identified in \cref{app:legacy-families}; the final
Family-II band uses the analytic propagation in \cref{app:bridge},
and the Family-III--IV records appear in \cref{app:f985}.
Substitution of \eqref{eq:half-normalization} turns the certified
pair and closure inequalities into those of Proposition~\ref{prop:induction}.
\end{proof}

\begin{table}[htbp]
\centering\small
\caption{Parameter rows. The last column is the highest Chebyshev index, not the degree of $B$.}
\label{tab:all-intervals}
\begin{tabular}{clrrrr}
\toprule
Family & Parameter interval & $\phi$ & $\eta$ & $\mu$ & $d$\\
\midrule
I & $s\in[0.825,0.84]$ & 0.505 & 1.2 & 0.209 & 16\\
I & $s\in[0.805,0.825]$ & 0.51 & 1.2 & 0.209 & 16\\
I & $s\in[0.77,0.805]$ & 0.54 & 1.2 & 0.209 & 16\\
I & $s\in[0.7,0.77]$ & 0.54 & 1.2 & 0.209 & 16\\
I & $s\in[0.6,0.7]$ & 0.58 & 1.18 & 0.209 & 14\\
I & $s\in[0.5,0.6]$ & 0.64 & 1.16 & 0.2053 & 14\\
I & $s\in[0.49,0.51]$ & 0.69 & 1.15 & 0.2015 & 12\\
I & $s\in[0.38,0.49]$ & 0.65 & 1.1 & 0.203 & 18\\
I & $s\in[0.33,0.38]$ & 0.65 & 1.1 & 0.203 & 18\\
I & $s\in[0.28,0.33]$ & 0.65 & 1.1 & 0.203 & 18\\
II & $s\in[0.24,0.28]$ & 0.7 & 1.15 & 0.2078 & 16\\
II & $s\in[0.21,0.24]$ & 0.7 & 1.15 & 0.2078 & 18\\
II & $s\in[0.195,0.21]$ & 0.7 & 1.15 & 0.2078 & 20\\
II & $s\in[0.19,0.195]$ & 0.7 & 1.15 & 0.2075 & 22\\
II & $s\in[0.18888,0.19]$ & 0.7 & 1.163806 & 0.20747737 & 22\\
\midrule
III & $\rho\in[0.982,0.984]$ & 0.723 & 1.066 & 0.2079 & 26\\
III & $\rho\in[0.984,0.9846]$ & 0.723 & 1.066 & 0.2079 & 30\\
III & $\rho\in[0.9846,0.9849]$ & 0.723 & 1.066 & 0.2079 & 32\\
III & $\rho\in[0.9849,0.985]$ & 0.723 & 1.066 & 0.2079 & 32\\
IV & $\rho\in[0.985,0.9855]$ & 0.725739 & 1.070345 & 0.20848 & 38\\
\bottomrule
\end{tabular}
\end{table}

%\begin{table}[htbp]\centering\small
%\caption{Square-root parameter rows. The last column is the highest Chebyshev index, not the degree of $B$.}\label{tab:all-intervals}
%\begin{tabular}{ccrrrr}\toprule
%Family & $s$ interval & $\phi$ & $\eta$ & $\mu$ & $d$\\\midrule
%II&$[0.19,0.195]$&0.7&1.15&0.2075&22\\
%II&$[0.195,0.21]$&0.7&1.15&0.2078&20\\
%II&$[0.21,0.24]$&0.7&1.15&0.2078&18\\
%II&$[0.24,0.28]$&0.7&1.15&0.2078&16\\
%I&$[0.28,0.33]$&0.65&1.1&0.203&18\\
%I&$[0.33,0.38]$&0.65&1.1&0.203&18\\
%I&$[0.38,0.49]$&0.65&1.1&0.203&18\\
%I&$[0.49,0.51]$&0.69&1.15&0.2015&12\\
%I&$[0.5,0.6]$&0.64&1.16&0.2053&14\\
%I&$[0.6,0.7]$&0.58&1.18&0.209&14\\
%I&$[0.7,0.77]$&0.54&1.2&0.209&16\\
%I&$[0.77,0.805]$&0.54&1.2&0.209&16\\
%I&$[0.805,0.825]$&0.51&1.2&0.209&16\\
%I&$[0.825,0.84]$&0.505&1.2&0.209&16\\
%\bottomrule\end{tabular}\end{table}
%
%
%\begin{table}[htbp]\centering\small
%\caption{Additional rows in the same interface.}\label{tab:half-extra}
%\begin{tabular}{clrrrr}\toprule
%Family & $s$ interval & $\phi$ & $\eta$ & $\mu$ & $d$\\\midrule
%II & $s\in[.18888,.19]$ & .7 & 1.163806 & .20747737 & 22\\
%III & $\rho\in[.982,.984]$ & .723 & 1.066 & .2079 & 26\\
%III & $\rho\in[.984,.9846]$ & .723 & 1.066 & .2079 & 30\\
%III & $\rho\in[.9846,.9849]$ & .723 & 1.066 & .2079 & 32\\
%III & $\rho\in[.9849,.985]$ & .723 & 1.066 & .2079 & 32\\
%IV & $\rho\in[.985,.9855]$ & .725739 & 1.070345 & .20848 & 38\\\bottomrule
%\end{tabular}
%\end{table}

\begin{proof}[Proof of Theorem~\ref{thm:interval} for $0\le\rho\le\rhoStar$]
Apply Corollary~\ref{cor:ind-symmetry} to every
row. Their union covers
$\rho_0=\sqrt{184}/25\le\rho\le1971/2000$:
the Family I--II rows cover $.19\le s\le.84$, the extra II row reaches
$\rho_1=\sqrt{150675679}/12500$, and
\[
 \rho_1^2-(491/500)^2=27/78125000>0
\]
gives the overlap with III. The remaining bands meet at their endpoints.

For $0<\rho<\rho_0$ use the entropy-energy inequality
of Lemma~\ref{sg:main}; see details in Appendix \ref{sg:section}. Put
\begin{equation}\label{eq:psi-main}
 \psi(u)=4-2\sqrt2J(u),\qquad d_t=T_{e^{-t}}g,\qquad
 \psi(a(t))=\E\psi(d_t),\qquad t_0=-\log\rho_0.
\end{equation}
The certified value at $t_0$ gives $a(t_0)\le\rho_0$. Moreover,
\[
 \psi'(a)a'=-\sum_i\E[D_id_tD_i\psi'(d_t)]\le0.
\]
Hence $a(t)\le\rho_0$ for $t\ge t_0$, so Lemma~\ref{sg:main}
applies throughout this trajectory and gives $a'\le-a$ whenever $a>0$.
Consequently $a(t)\le a(t_0)e^{-(t-t_0)}\le e^{-t}$; the zero-amplitude
case is immediate. 
%This is exactly $\E J(T_\rho g)\ge J(\rho)$.
Thus, for $t > t_0$,
\begin{align}
 \E\psi(T_\rho g)=\psi(a(t))\le\psi(e^{-t})=\psi(\rho),
\end{align}
equivalently, for $\rho < \rho_0$,
\[
 \E J(T_\rho g)\ge J(\rho),
\]
implying the conjecture for \(0 <\rho < \rho_0\). 
%Combining this with Corollary~\ref{cor:ind-interval} yields Theorem~\ref{thm:interval}.
At $\rho=0$ the comparison is an identity. This proves \eqref{eq:result-interval} on $[0,\rhoStar]$. At $\rho=\rhoStar$ the Family~IV row also supplies the pointwise estimate used in Section~\ref{high:sec:kernel}.
\end{proof}

\section{The half-order comparison at high correlation}\label{sec:high}
Write $p_0=(1-\rhoStar)/2=29/4000$. We now prove \eqref{eq:result-interval}
for $0<p\le p_0$. The pointwise two-point inequality \eqref{eq:ind-pair}
will again be used after splitting a coordinate. This time we apply it to
both the kernel and its reflection before substituting the child bounds.
The geometric mean is invariant under $(Y_1,Y_2)\mapsto(\tau Y_1,\tau^{-1}Y_2)$.
We choose $\tau$ to balance the parent costs. Any remaining imbalance in the child costs
then yields a quadratic term in the induction step.

\subsection{An induction with complementary costs}\label{high:sec:ind}
Let $G$ be a continuous concave function on $[0,1]$ positive in the interior and zero at the endpoints, with $G(t)+\check G(t)=2F(t)$, where $\check G(t)=G(1-t)$. For $0<p<1/2$ and $c=F(p)$ define
\begin{equation}
 Y_1(f)=\E G(T_\rho f)/c,\quad Y_2(f)=\E\check G(T_\rho f)/c,\quad
 \mathcal H(f)=\sqrt{Y_1(f)Y_2(f)},\quad m=2\E f-1 .
\end{equation}
Since $G+\check G=2F$, the arithmetic--geometric mean inequality gives
\[
 \frac{\E F(T_\rho f)}{c}=\frac{Y_1(f)+Y_2(f)}2\ge\mathcal H(f).
\]
It is enough to show $\mathcal H(f)\ge B(m)$ for a profile with $B(0)=1$.
The same sequence of coordinate sorts in Lemma~\ref{lem:compression}
decreases both concave costs and preserves $m$, so we may assume $f$ is increasing.

For an increasing function split on an active coordinate, write $f_-\le f_+$ for its sections and $(u,v)=(T_\rho f_-,T_\rho f_+)$ for their posteriors on the suffix cube. The influence $x=\E(v-u)>0$ gives section sign means $m-x$ and $m+x$. For fixed posterior values put $z=v-u$. With $s$ here denoting an interpolation fraction, define
\begin{align}
 D_s&=[G(u+sz)+G(v-sz)-G(u)-G(v)]/2,\nonumber\\
 S&=\phi G(v)+(1-\phi)G(u),\qquad W=z-[G(v)-G(u)]/d.\label{high:eq:DSW}
\end{align}
This is the notation of Proposition~\ref{prop:induction}, with $D=D_p$. The kernels below satisfy its pointwise inequality
\begin{equation}
                  D_p(S+\eta D_p)\ge \kappa c^2 W^2              \label{high:eq:pair}
\end{equation}
for all $0\le u\le v\le1$, with $1/2\le\phi<1$ and $\eta,\kappa,d>0$. Put $k=2c/d$. Write $Y_{i,\pm}=Y_i(f_\pm)$ and $e_i=Y_i(f)-(Y_{i,+}+Y_{i,-})/2\ge0$. By Cauchy--Schwarz on the suffix, $\E D_p\,\E(S+\eta D_p)\ge\kappa c^2(\E W)^2$. Hence
\begin{align}
 e_1(Q_1+\eta e_1)&\ge\kappa[x-k(Y_{1,+}-Y_{1,-})/2]^2,\nonumber\\
 e_2(Q_2+\eta e_2)&\ge\kappa[x+k(Y_{2,+}-Y_{2,-})/2]^2,\label{high:eq:two}
\end{align}
where $Q_1=\phi Y_{1,+}+(1-\phi)Y_{1,-}$ and $Q_2=(1-\phi)Y_{2,+}+\phi Y_{2,-}$. The second line follows by applying \eqref{high:eq:pair} to $(1-v,1-u)$.

\begin{lemma}\label{high:lem:split}
Let $0\le b_\pm\le\mathcal H(f_\pm)$, $y=(b_++b_-)/2$, $P=\mathcal H(f)$, $T=P-y$, $\omega=2\phi-1$ and $\beta=(\eta-1)_+$. Under \eqref{high:eq:two}, $T\ge0$ and
\begin{equation}
        \kappa x^2\le T(P+\beta T)+\tfrac12(\omega T+2\kappa kx)^2 . \label{high:eq:basic}
\end{equation}
\end{lemma}
\begin{proof}
For a nonconstant parent both costs are positive. Set $\tau=\sqrt{Y_2(f)/Y_1(f)}$. Multiplying the first cost by $\tau$ and the second by $1/\tau$ makes both parent costs equal to $P$. Write
\[
 (\tau Y_{1,\pm},\tau^{-1}Y_{2,\pm})
       =(v_\pm+h_\pm,v_\pm-h_\pm),
\]
put $r=(h_+-h_-)/2$, $\bar v=(v_++v_-)/2$, and set $e=P-\bar v\ge0$. Multiply the two inequalities in \eqref{high:eq:two} by $\tau^2$ and $\tau^{-2}$ respectively. The averages of the scaled first factors and the scaled $Q_i$ are $e$ and $\bar v+\omega r$, respectively.
The two signed expressions on the right have scaled average $x(\tau+\tau^{-1})/2-kr$.
Taking square roots, averaging, and applying Cauchy--Schwarz to the left sides gives
\[
 \sqrt{e[P+\omega r+(\eta-1)e]}\ \ge\
 \sqrt{\kappa}\left[\tfrac{x}{2}(\tau+\tau^{-1})-kr\right]_+ .
\]
Since $\tau+\tau^{-1}\ge2$,
\[
 e[P+\omega r+(\eta-1)e]\ge\kappa(x-kr)_+^2\ge\kappa(x^2-2kx|r|).
\]
Since $h_\pm^2\le(v_\pm-b_\pm)(v_\pm+b_\pm)$, Cauchy--Schwarz gives
\[
 r^2\le\left(\frac{|h_+|+|h_-|}{2}\right)^2
      \le(\bar v-y)(\bar v+y)\le 2P(\bar v-y).
\]
Thus $0\le e\le T-r^2/(2P)$. Use this estimate in $Pe$ and $e\le T$ elsewhere to obtain
\[
 \kappa x^2\le PT+\beta T^2-r^2/2+(\omega T+2\kappa kx)|r|.
\]
Maximizing the last two terms in $|r|$ proves \eqref{high:eq:basic}.
\end{proof}

For a fixed $p$ we may first decrease $\kappa$ to $K>0$ in \eqref{high:eq:pair}. After Lemma~\ref{high:lem:split} we may increase $k$ to $k_*$ because all terms in the square in \eqref{high:eq:basic} are nonnegative. Write $t=\sqrt p$. Whenever $T\ge0$ and $y\ge0$ define
\begin{equation}
 \Psi_t(T;y,x)=\frac{yT+(1+\beta+\omega^2/2)T^2}{K}
              +2\omega k_* xT+2K k_*^2 x^2 .                    \label{high:eq:psi}
\end{equation}
Lemma~\ref{high:lem:split} says $x^2\le\Psi_t(P-y;y,x)$. The following observation handles both the finite recursion and the induction in arbitrary dimension.

\begin{lemma}\label{high:lem:endpoints}
On a closed interval $I$ suppose $K>0$ and $k_*\ge0$ are increasing affine functions of $t$, $\omega\ge0$ is constant, and $\beta\ge0$ is convex and nonincreasing. Suppose $2K k_*^2<1$. For each endpoint $s$ of $I$ define
\[
 a_s=1+\beta_s+\omega^2/2,\qquad b_s=y+2\omega K_s k_{*,s}x,\qquad
 g_s=K_s(1-2K_s k_{*,s}^2).
\]
Set
\begin{equation}
 \mathcal R_s(y,x)=y+\frac{2g_s x^2}{b_s+\sqrt{b_s^2+4a_sg_sx^2}} .   \label{high:eq:finite}
\end{equation}
If \eqref{high:eq:two} holds with the preceding bounds, then for every active split $x>0$ at a parameter $t\in I$ satisfying these bounds,
\begin{equation}
                         P\ge\min_{s\in\partial I}\mathcal R_s(y,x).     \label{high:eq:root}
\end{equation}
Each $\mathcal R_s$ is increasing in $y$. If the child bounds hold with $b_\pm=B(m\pm x)$, where $B$ is even and concave, $B(0)=1$, $B(\pm1)=0$, and $y=[B(m+x)+B(m-x)]/2$, put $A=(B(m)-y)/x^2$. The induction $P\ge B(m)$ then follows from the two endpoint inequalities
\begin{equation}
 A B(m)+\beta_s(Ax)^2+\tfrac12(\omega Ax+2K_s k_{*,s})^2\le K_s,
                    \qquad s\in\partial I .                     \label{high:eq:closure}
\end{equation}
\end{lemma}
\begin{proof}
For fixed $T,y,x\ge0$, \eqref{high:eq:psi} is convex in $t$. Indeed $1/K$ and $\beta$ are nonnegative, convex, and nonincreasing, so their product is convex. Likewise $Kk_*^2$ is the product of nonnegative, convex, nondecreasing functions. The remaining term is affine. Thus one endpoint has $\Psi_s(P-y;y,x)\ge x^2$. At that endpoint $\Psi_s(0;y,x)<x^2$ and the polynomial increases strictly with $T\ge0$. Its unique positive root at level $x^2$ satisfies $a_sT^2+b_sT=g_sx^2$, giving \eqref{high:eq:root}. Implicit differentiation gives $\partial_y(y+T)=1-T/(2a_sT+b_s)>0$. Finally \eqref{high:eq:closure} is exactly $\Psi_s(Ax^2;y,x)\le x^2$ after division by $x^2$. Both endpoint roots are therefore at least $Ax^2$, and $y+Ax^2=B(m)$.
\end{proof}

\subsection{Averaging the two-point gain}\label{high:sec:kernel}
For $0<p\le p_1:=23/10000$, use \eqref{eq:ind-G} with $\Lambda=L$, namely
\begin{equation}
 G(t)=F(t)\frac{2t+F(t)L(F(t))}{1+F(t)L(F(t))},\quad
 L(w)=d-.631w+1.294w^2,\quad d=1.347 .                         \label{high:eq:kernel}
\end{equation}
The symmetry identity follows by substitution, $L>0$, and $G'(0+)=d$. For $\phi=.81$ and $\lambda=.805$, the first polynomial certificate gives
\begin{equation}
           \tfrac{v-u}{2}[G'(u)-G'(v)]S\ge\lambda W^2,
           \qquad 0<u<v<1 .                                       \label{high:eq:gen}
\end{equation}
In particular, $G$ is concave because $S>0$. To check \eqref{high:eq:gen} substitute $t=4q^2/(1+q^2)^2$ and $F(t)=2q(1-q)/(1+q^2)$, $0\le q\le1$. The checker takes the derivative of the resulting rational function and divides by $dt/dq$. It verifies the signs of its denominators in the interior, clears them and divides out $(q_u-q_v)^2(1+q_u^2)^2(1+q_v^2)^2$. Substitution of $q_u=1-y$, $q_v=1-xy$ covers the ordered triangle. All Bernstein coefficients are nonnegative after subdivision into seven dyadic squares.

\begin{lemma}\label{high:lem:transfer}
Suppose \eqref{high:eq:gen} holds and $1/2\le\phi<1$. Write $\gamma=(2\phi-1)/(1-\phi)$. For any $0<p<1/2$ and $\delta>0$, \eqref{high:eq:pair} holds with
\begin{equation}
 \kappa=\frac{\lambda p(1-p)}{c^2(1+\delta)(1+\gamma p/2)},\qquad
 \eta=\frac{\phi+4\lambda p/[\delta d^2(1-2p)]}{1+\gamma p/2}.
 \label{high:eq:constants}
\end{equation}
\end{lemma}
\begin{proof}
Put $u_s=u+sz$, $v_s=v-sz$, and let $S_s,W_s$ be formed at these endpoints. Let $r_u,r_v$ be the increments of $G(u_s),G(v_s)$ above their respective chords. Concavity gives $r_u,r_v\ge0$ and $r_u+r_v=2D_s$. The chord part of $S_s-S$ equals $s(2\phi-1)[G(u)-G(v)]\le\gamma sS$. The remainder is at most $2\phi D_s$. Also
\[
 S_s\le(1+\gamma s)S+2\phi D_s,\qquad
 (1-2s)|W|=|W_s+(r_v-r_u)/d|\le |W_s|+2D_s/d .
\]
Young's inequality gives $W_s^2\ge (1-2s)^2W^2/(1+\delta)-4D_s^2/(\delta d^2)$. Equation~\eqref{high:eq:gen} at $(u_s,v_s)$ gives $D'_s S_s\ge\lambda W_s^2/(1-2s)$. The function $D_s$ is increasing and concave on $[0,p]$, with $D_0=0$. Indeed $D_s'=z[G'(u_s)-G'(v_s)]/2\ge0$, and both summands in its definition are concave in $s$. Consequently
\begin{equation}
 \int_0^p sD'_s\,ds=pD_p-\int_0^p D_s\,ds\le pD_p/2.          \label{high:eq:moment}
\end{equation}
Integrating the bounds and using $D_s\le D_p$ yields
\[
 (1+\gamma p/2)S D_p+\phi D_p^2
 \ge \frac{\lambda p(1-p)}{1+\delta}W^2-
       \frac{4\lambda p}{\delta d^2(1-2p)}D_p^2 .
\]
Rearranging gives \eqref{high:eq:constants}. Continuity extends the final inequality to boundary pairs.
\end{proof}

\paragraph{The two parameter intervals.}
We use $0<p\le p_1$ for the kernel in \eqref{high:eq:kernel}, and $p_1\le p\le p_0$ for Family~IV. Use the following rational outer intervals for $t=\sqrt p$:
\[
 I_L=[0,.048],\qquad I_H=[.04795,.08515].
\]
Estimates on an outer interval are used for the actual noise probabilities lying in its specified regime. In both rows take the affine upper bound
\begin{equation}
 k_*(t)=\frac{2}{d}\big[(1-u)t+u^2/2\big].                      \label{high:eq:kstar}
\end{equation}
Indeed $c=t-t^2/(1+\sqrt{1-t^2})\le t-t^2/2\le(1-u)t+u^2/2$. For all $t\le.08515$ we also have $c\ge t-.51t^2$, since $\sqrt{1-t^2}>.99$.

For $I_L$, set $u=.024$, $\phi=.81$, $d=1.347$, $\beta=0$, and
\begin{equation}
                             K_L(t)=.805+.34t .                    \label{high:eq:low}
\end{equation}
Take $\delta=9.5p$ in Lemma~\ref{high:lem:transfer}. Its value of $\eta$ is at most one because $.81+4\lambda/[9.5d^2(1-2\cdot.048^2)]<1$. We may increase $\eta$ to one. Since $p(1-p)/c^2=(1+c/2)^2\ge1+t-.51t^2$, it suffices for \eqref{high:eq:low} to check
\[
 \lambda(1+t-.51t^2)-(.805+.34t)(1+9.5t^2)(1+\gamma t^2/2)\ge0.
\]
The constant term is zero, the linear coefficient is positive, and all higher coefficients are nonpositive. Dividing by $t$ gives a decreasing polynomial whose value at $.048$ is positive. This proves the assertion throughout $I_L$.

For $I_H$ take $L=\Lambda_{\mathrm{IV}}$ in \eqref{eq:half-kernels}, with
$d=L(0)=1.32889710$, $\phi=.725739$, $\eta_0=1.070345$ and $\mu_0=.20848$.
At $p_0$, the Family~IV row of Table~\ref{tab:all-intervals} has
$\kappa_0 F(p_0)^2=\mu_0 s_0^2=4\mu_0p_0(1-p_0)$, where $s_0=2\sqrt{p_0(1-p_0)}$.
Thus Lemma~\ref{lem:ind-scalar} gives $D_{p_0}\ge0$ and $D_{p_0}(S+\eta_0D_{p_0})\ge4\mu_0p_0(1-p_0)W^2$. The first inequality implies concavity of $G$. To see this, repeatedly move each endpoint a fraction $p_0$ toward the other. Their separation tends to zero and their sum of costs increases. The limit gives midpoint concavity, hence concavity by continuity. Now $D_p\ge(p/p_0)D_{p_0}$ for $p\le p_0$. Thus \eqref{high:eq:pair} holds with
\[
 \eta=\eta_0p_0/p,\qquad \kappa=\mu_0(1-p_0)(2+c)^2/(1-p),
\]
using $c(2+c)=2\sqrt{p(1-p)}$. Take $u=.066$, $\beta=\eta_0p_0/t^2-1$ and
\begin{equation}
 K_H(t)=4\mu_0(1-p_0)\big[1+t+.70(2ut-u^2)\big].              \label{high:eq:high}
\end{equation}
To see $K_H\le\kappa$, observe that $(1+c/2)^2\ge1+t-.30t^2$, since $(1-.51\cdot.08515)^2/4-.51\ge-.30$. Also
$(1+t-.30t^2)/(1-t^2)\ge1+t+.70t^2$ and $t^2\ge2ut-u^2$. This proves \eqref{high:eq:high}. On $I_H$, $\beta$ is positive, decreasing, and convex. On both intervals $K>0$, $k_*>0$, and $2K k_*^2<1$, as is checked at the right endpoints. Thus Lemma~\ref{high:lem:endpoints} applies.

\subsection{One profile for every dimension}\label{high:sec:finite}
For an increasing function, the flip influence $\operatorname{Inf}_i(f)=\Pr(f(X)\ne f(X^{(i)}))$ equals $\E[(2f-1)X_i]$. The smallest influence among any $h$ active coordinates is bounded by the average of these correlations. At fixed mean, rearrangement maximizes the correlation with $h^{-1}\sum_{i=1}^h X_i$ by assigning the positive mass to its largest values first, allowing a fraction of the last layer. Thus some active coordinate has $0<x\le b_h(m)$. This bound applies whenever the function has at least $h$ active coordinates. The envelope $b_h$ starts at $(-1,0)$, is linear between successive vertices, and has vertices
\begin{equation}
 \left(-1+2^{1-h}\sum_{i=0}^j\binom hi,\quad
 \frac{2^{1-h}}h\sum_{i=0}^j(h-2i)\binom hi\right),
                         \qquad j=0,\ldots,h .                    \label{high:eq:polygon}
\end{equation}
We take $h=17$ throughout and use a single polynomial
\begin{equation}
 B(m)=(1-m^2)\left[1+10^{-8}\sum_{i=1}^{15}a_i
                     \{T_{2i}(m)-T_{2i}(0)\}\right],             \label{high:eq:B}
\end{equation}
where $T_j$ is the Chebyshev polynomial of the first kind. The integer coefficients $a_1,\ldots,a_{15}$, read by rows, are
\[
\begin{array}{rrrrr}
33828373&13139716&6693062&3806582&2282153\\
1400446&864777&528316&320084&184620\\
98539&48895&20222&7648&-421 .
\end{array}
\]
The identities $B(0)=1$ and $B(\pm1)=0$ hold by construction. The verifier checks $-B''\ge0$ by Bernstein coefficients. For this profile $A$ is a polynomial by cancellation of the odd powers of $x$. The residual (right side minus left side) in \eqref{high:eq:closure} is also a polynomial. By evenness of $B$ it suffices to check $0\le m\le1$. On each linear piece of the exact polygon \eqref{high:eq:polygon}, take $x=v b_{17}(m)$ and rescale $m$ affinely to $[0,1]$. The resulting bivariate polynomial must be nonnegative on $[0,1]^2$. The verifier performs this test at $t=0,.048,.04795,.08515$, obtaining respectively $15,9,18,9$ accepted rectangles. By Lemma~\ref{high:lem:endpoints} these four tests establish closure throughout the two regimes, in every dimension with at least seventeen active coordinates.

\paragraph{Five-coordinate initialization.}
Fix a vertex $w$ and let $n_j(w)$ count vertices of opposite output at Hamming distance $j$. The probability $e_w=\Pr(f(Y)\ne f(w)\mid X=w)$ satisfies
\begin{equation}
 e_w=pH_w(p),\qquad H_w(p)=\sum_{j=1}^5 n_j(w)p^{j-1}(1-p)^{5-j}.
\end{equation}
The identity $F(z)(2+F(z))=2\sqrt{z(1-z)}$ gives
\begin{equation}
 \frac{F(e_w)}{F(p)}=
  \sqrt{\frac{H_w(p)(1-e_w)}{1-p}}\,
       \frac{2+F(p)}{2+F(e_w)} .                                 \label{high:eq:base}
\end{equation}
Its right side extends continuously to $p=0$ with value $\sqrt{n_1(w)}$. For the two orientations multiply \eqref{high:eq:base} by
$[2z+F(e_w)L(F(e_w))]/[1+F(e_w)L(F(e_w))]$, using $z=T_\rho f(w)$ for the first cost and $z=1-T_\rho f(w)$ for the second. The two choices are $e_w$ and $1-e_w$, in the order determined by $f(w)$. For each function average each orientation separately over $w$ and take the geometric mean.

On a closed interval $[l,r]$ the verifier encloses $H_w$ by substituting $l^{j-1}(1-r)^{5-j}$ and $r^{j-1}(1-l)^{5-j}$ for the corresponding factors. These bounds give $0\le e_w\le1/2$ on the intervals used, so monotonicity bounds $F(e_w)$ by its endpoint values. Interval evaluation of \eqref{high:eq:base} and of $L$ gives uniform lower costs. Enumeration by ordered sections $f_-\le f_+$ gives all 7,581 increasing five-bit indicators. Permuting coordinates preserves the costs. Removing the two constants and the dictators leaves 207 permutation classes. Constants and dictators contribute their exact normalized costs zero and one, respectively. For each kernel, divide its noise interval into sixteen equal closed subintervals. Take the minimum at each positive-set size across all classes and all sixteen subintervals. The resulting single array is valid over the entire regime. Taking this minimum before propagation allows the same child bounds to be used for every $p$ in the regime.

\paragraph{Finite propagation.}
For $6\le n\le16$ let $j$ be the positive-set size. A function with an inactive coordinate inherits the preceding bound at size $j/2$. Otherwise choose a least-influence coordinate. The two section sizes are $(j\pm\Delta)/2$, where $x=\Delta/2^{n-1}$, $\Delta\equiv j\pmod2$, and
\begin{equation}
 0<\Delta\le\min\{j,2^n-j,2^{n-1}b_n(2j/2^n-1)\}.
\end{equation}
Use the child array in \eqref{high:eq:root} and minimize over all such splits and the eligible inactive case. The increasing dual $1-f(-\cdot)$ interchanges the two costs and permits reflection of the array. Run this recursion once per kernel using the endpoints of $I_L$ or $I_H$ at every step. The verifier checks that each final lower array dominates \eqref{high:eq:B} at every one of the $65{,}537$ possible means. Adjoining dummy coordinates covers every dimension below sixteen as well.

\begin{proof}[Completion of the proof of Theorem~\ref{thm:interval}]
Induct on the number of active coordinates. Through sixteen the finite array gives $\mathcal H(f)\ge B(m)$. Above sixteen, split as in \eqref{high:eq:polygon} with $h=17$. The section bounds and \eqref{high:eq:closure} imply the same inequality for the parent. At balance, $(Y_1+Y_2)/2\ge\mathcal H(f)\ge B(0)=1$, so $\E F(T_\rho f)\ge F(p)$ for $0<p\le29/4000$.
By \eqref{eq:normalization-identity}, this is precisely \eqref{eq:result-interval}
for $\rhoStar\le\rho<1$. Section~\ref{sec:interval} covers $0\le\rho\le\rhoStar$.
At $\rho=1$, Booleanity gives $J(T_1g)=J(1)=1$ pointwise.
A signed coordinate satisfies $T_\rho g=\rho g$ and hence attains equality throughout.
\end{proof}
\par

\section{Upward transfer and the direct power comparison}\label{sec:power052}

%\section{Exponent transfer and the Hellinger tail}\label{sec:exponent}
\begin{lemma}[Upward transfer]\label{a52:lem:upward-alpha}
For $0<a<b<1$, $0\le r\le1$, and any random variable $|U|\le1$,
\[
 \E J_a(U)\ge J_a(r)\quad\Longrightarrow\quad\E J_b(U)\ge J_b(r).
\]
The map $\Gamma_{b,a}=J_b\circ J_a^{-1}$, with inverse on $[0,1]$,
is increasing and strictly convex on $[1,2^{1-a}]$.
\end{lemma}
\begin{proof}
For $u=\tanh x$ and $z=1-a$,
\[
 \frac{J_a''(u)}{J_a'(u)}
 =\frac{z\tanh x+z\coth(zx)}{1-u^2}.
\]
Its numerator strictly increases in $z$, because
$\tanh x+\coth(zx)-zx\operatorname{csch}^2(zx)>0$.
Thus $J_b''/J_b'<J_a''/J_a'$. Since both first derivatives are negative,
the chain rule gives $\Gamma_{b,a}'>0$ and $\Gamma_{b,a}''>0$.
Jensen and monotonicity yield
$\E J_b(U)\ge\Gamma_{b,a}(\E J_a(U))\ge J_b(r)$.
\end{proof}
\par

\begin{proof}[Proof of Theorem~\ref{thm:exponent}]
The case $\alpha=1/2$ is Theorem~\ref{thm:interval}, since $J_{1/2}=J$.
For $1/2<\alpha<1$ apply Lemma~\ref{a52:lem:upward-alpha} with $a=1/2$,
$b=\alpha$, $U=T_\rho g$, and $r=\rho$. This gives
$\E J_\alpha(T_\rho g)\ge J_\alpha(\rho)$ for every $0\le\rho\le1$.
\end{proof}

\subsection{A direct proof for orders at least \texorpdfstring{$13/25$}{13/25}}\label{sec:direct-power}
The following argument for $13/25\le\alpha<1$ uses the one-sided half-order estimate only up to $\rhoStar$.
It supplies a second proof on that range, using the following Hellinger contraction theorem.
\par

\begin{theorem}[Hellinger contraction \cite{OpenAI}]\label{thm:hellinger}
For every Boolean $g:\{-1,1\}^n\to\{-1,1\}$ of mean $m$, 
\begin{equation}\label{eq:hellinger-input}
 H(m)-\E H(T_\rho g)\le1-H(\rho).
\end{equation}
Thus $\E H(T_\rho g)\ge H(\rho)$ when $g$ is balanced.
\end{theorem}
%This external result is used only where stated. 
% the square-root interval
%has its own scalar certificates.

%\subsection{One curvature calculation}
Put $\alpha_*=(5-\sqrt{13})/2$ and
$\beta_a(y)=J_a(H^{-1}(y))=J_a(\sqrt{1-y^2})$ for $y\in [0,1]$. For $1/2<a<1$, set $z=1-a$ and
\[
 R_z(u)=\operatorname{arctanh}\frac{zu}{1-zu^2}
              -z\operatorname{arctanh}u.
\]
The inverse-hyperbolic-tangent argument lies in $(0,1)$, and differentiation gives
\begin{align}\label{eq:transfer-curvature}
 \beta_a''(y)&=\frac{u(1-u^2)J_a''(u)-J_a'(u)}{u^3},\qquad u=\sqrt{1-y^2},\\
 R_z'(u)&=\frac{zu^2[(z^2+3z-1)-z(1+z)u^2]}
 {(1-u^2)[(1-zu^2)^2-z^2u^2]},
 \nonumber
\end{align}
The sign of $\beta_a''(y)$ is opposite to that of $R_z(u)$: indeed its
numerator is a positive multiple of
$(1-zu^2)\tanh(z\operatorname{arctanh}u)-zu$.
If $a\ge\alpha_*$, then $R_z'<0$, so $\beta_a$ is strictly convex.
If $1/2<a<\alpha_*$, then $R_z'$ changes sign once from positive to
negative; since $R_z(0)=0$ and $R_z(u)\to-\infty$ at $1$, $\beta_a$
has exactly one inflection point $c_a$, being convex before it and
concave after it. In both cases $\beta_a$ is increasing on $[0,1]$.

%\begin{proposition}[Direct Hellinger-to-power transfer]\label{prop:direct-transfer}
%Inequality  \eqref{eq:result-exponent} holds for
%$\alpha_*\le a<1$ at every correlation. At interior correlations, equality
%holds exactly for signed dictators.
%\end{proposition}
%\begin{proof}
%For $U=T_\rho g$, convexity and \eqref{eq:hellinger-input} give
%\[
% \E J_a(U)=\E\beta_a(H(U))
% \ge\beta_a(\E H(U))\ge\beta_a(H(\rho))=J_a(\rho).
%\]
%Equality forces $|U|\equiv\rho$. Parseval then eliminates all Fourier
%levels above one; the degree-two coefficients of $g^2=1$ show that a
%balanced Boolean linear function has only one nonzero coefficient.
%\end{proof}
The threshold is intrinsic to this convexity argument, since
$\beta_a''(1)=2^{1-a}a(a-1)(a^2-5a+3)/3<0$ for $a<\alpha_*$.
At $a=1/2$, $\beta_{1/2}(y)=\sqrt{1+y}$ is concave.

%\subsection{Upward transfer and supporting lines}\label{a52:sec:alpha-transfer}

%For balanced Boolean inputs and $0<\rho<1$, equality after a strict
%exponent increase forces $|T_\rho g|\equiv\rho$, hence a signed dictator
%by the preceding Parseval argument. Moreover, the set of universal valid
%exponents in $[1/2,1)$, if nonempty, is $[a_{\rm crit},1)$: it is upward
%closed by the theorem and relatively closed by continuity for each
%finite $(n,g,\rho)$.

For $1/2<a<\alpha_*$, define $\tau_a\in(0,c_a)$ by
\begin{equation}\label{a52:eq:alpha-tangent}
 \beta_a(1)-\beta_a(\tau_a)=(1-\tau_a)\beta_a'(\tau_a).
\end{equation}
Existence and uniqueness follow from
$M_a(y)=\beta_a(1)-\beta_a(y)-(1-y)\beta_a'(y)$:
$M_a(0)>0$, $M_a'=-(1-y)\beta_a''(y)$, and $M_a<0$ on $[c_a,1)$.
\begin{lemma}\label{lem:convex}
The greatest convex minorant $\beta_a$ is
\begin{equation}\label{a52:eq:alpha-envelope}
 \underline\beta_a(y)=
 \begin{cases}
  \beta_a(y),&y\le\tau_a,\\
  \beta_a(\tau_a)+\beta_a'(\tau_a)(y-\tau_a),&y\ge\tau_a.
 \end{cases}
\end{equation}
Consequently
\begin{equation}\label{a52:eq:alpha-moment-optimum}
 \inf_{|U|\le1,\ \E H(U)\ge s}\E J_a(U)=\underline\beta_a(s).
\end{equation}
\end{lemma}

%Indeed the tangent lies below $\beta_a$ by its convex--concave curvature
%pattern, and any convex minorant lies below the chord from $\tau_a$ to $1$.
%Consequently
%\begin{equation}\label{a52:eq:alpha-moment-optimum}
% \inf_{|U|\le1,\ \E H(U)\ge s}\E J_a(U)=\underline\beta_a(s).
%\end{equation}
%Jensen proves the lower bound; equality is realized by $H(U)=s$ for
%$s\le\tau_a$, and by a law on $\{\tau_a,1\}$ with mean $s$ otherwise.
%In particular every tangent at $s\le\tau_a$ is a global supporting line.
%These scalar extremizers need not be realizable as Boolean noise laws.
%%These scalar laws already satisfy $\E U^2\le1-s^2$, since
%%$\E [H(U)^2]\ge \E [H(U)]^2$; they need not be realizable as Boolean noise laws.

Take $a=13/25$ in the common kernel \eqref{eq:unified-kernel}, so
$\gamma=12/13$. Five pairs $(N_i,P_i)$, with degrees $(6,2)$, and five
profiles $B_i=(1-m^2)Q_i$ are listed in
Appendix~\ref{a52:app:theorem2-complete}. Their crossover intervals are
\begin{equation}\label{a52:eq:a052-bands}
\begin{aligned}
 I_1&=[10^{-6},1/50000],& I_2&=[1/50000,1/2500],\\
 I_3&=[1/2500,13/10000],& I_4&=[13/10000,7/2000],\\
 I_5&=[7/2000,29/4000].
\end{aligned}
\end{equation}
The common pair, closure, base, and gate conditions are certified on
each complete band. All fifteen pair charts are complete, with
$370716$ accepted leaves; see \cref{a52:sec:a052-pair-method}.
Thus Proposition~\ref{prop:induction} applies without a new induction
argument or a change in normalization.

\begin{proof}[Direct proof for $13/25\le\alpha<1$]
First prove the assertion at $a=13/25$. The square-root bound of Section~\ref{sec:interval} and upward transfer give it for $\rho\le1971/2000$. The induction (Corollary~\ref{cor:ind-symmetry}) with the five rows of
\eqref{a52:eq:a052-bands} gives it for
$1971/2000\le\rho\le499999/500000$; see details in Appendix \ref{a52:app:theorem2-complete}.
For the remaining range set $p_0=10^{-6}$ and $s_0=2\sqrt{p_0(1-p_0)}$.
The exact root certificate in \cref{a52:sec:alpha-hellinger-tail} gives
\begin{equation}\label{a52:eq:a052-H-gap}
 \frac{832560563}{10^{12}}<
 \beta_a(1)-\beta_a(s_0)-(1-s_0)\beta_a'(s_0)
 <\frac{832560564}{10^{12}}.
\end{equation}
The supporting-line criterion  
therefore gives $s_0\le \tau_a$. 
%a global tangent minorant at every $0\le s\le s_0$.
For $U=T_\rho g$, $s=\sqrt{1-\rho^2}$, \cref{thm:hellinger} gives $\E H(U)\ge s$  and  \cref{lem:convex} yields  for $0\le s\le s_0$,
\[
 \E J_a(U)  \ge\underline\beta_a(s)
 = \beta_a(s)=J_a(\rho).
\]
%\[
% \E J_a(U)\ge\beta_a(s)+\beta_a'(s)(\E H(U)-s)
% \ge\beta_a(s)=J_a(\rho).
%\]
These three closed ranges cover $[0,1]$. Upward transfer proves the
claim for every $\alpha>a$, with equality classified by its strictness.
\end{proof}

\appendix
{\centering \Large  Appendices}
\section{An entropy-energy inequality for the square-root profile}
\label{sg:section}
The following entropy-energy inequality supplies the proof of Theorem \ref{thm:interval} for the case $\rho \le \sqrt{184}/25$.  
%To avoid confusion with the entropy kernel, write $\mathcal T$ for the
%change of variables; $p=\psi'$ and $q=\psi''$ are local notation.
Throughout this appendix, set
\begin{align}
\psi(x)&=4-2\bigl(\sqrt{1+x}+\sqrt{1-x}\bigr),\label{sg:psi}\\
p(x)&=\psi'(x)=(1-x)^{-1/2}-(1+x)^{-1/2},\nonumber\\
q(x)&=\psi''(x)=\frac12\bigl((1-x)^{-3/2}+(1+x)^{-3/2}\bigr),\nonumber\\
\mathcal T(x)&=\int_0^x\sqrt{q(t)}\,dt,\qquad -1<x<1.\label{sg:F}
\end{align}
The function $\mathcal T$ is odd with finite endpoint limits. Define a variant of Dirichlet form:
\begin{equation}
\mathcal E_\psi(d)=\sum_i\mathbb E[D_i d\,D_i p(d)].
\label{sg:energy}
\end{equation}

\begin{lemma}[Entropy-energy inequality]
\label{sg:main}
Let $d:\{-1,1\}^n\to(-1,1)$ satisfy $\mathbb Ed=0$, and define $a\in[0,1)$
by $\mathbb E\psi(d)=\psi(a)$.  If
\begin{equation}
a^2\le r_0:=\frac{184}{625}=0.2944,
\label{sg:r0}
\end{equation}
then
\begin{equation}
\mathcal E_\psi(d)\ge a p(a).
\label{sg:main-bound}
\end{equation}
For $a>0$, equality holds if and only if $d=\pm a x_i$ for a coordinate $i$.
If $a=0$, then $d=0$.
\end{lemma}

The parameter $a$ is fixed by the entropy level. At a crossing of the
Boolean comparison it equals $\rho$; continuation therefore also needs
the certified starting value from Section~\ref{sec:interval}.

\subsection{Properties of the auxiliary transform}
This subsection proves Lemmas~\ref{sg:omega-convex} and
\ref{sg:k-derivative}, which provide the convexity and derivative
estimates used in Lemma~\ref{sg:main}. The polynomial calculation for
Lemma~\ref{sg:k-derivative} is included in its own proof.

For $0\le v<\mathcal T(1)^2$, define
\begin{equation}
\Omega(v)=xp(x)-v,\qquad v=\mathcal T(x)^2,\quad x\ge0.
\label{sg:omega}
\end{equation}

\begin{lemma}[Convexity of the excess function]
\label{sg:omega-convex}
The function $\Omega$ is strictly convex on $(0,\mathcal T(1)^2)$, with
$\Omega(0)=\Omega'(0)=0$.  In particular, it is nonnegative and increasing,
and $\Omega(v)/v$ is increasing for $v>0$.
\end{lemma}

\begin{proof}
Differentiation yields
\begin{equation}\label{sg:omega-prime}
1+\Omega'(\mathcal T(x)^2)=\frac{p(x)+xq(x)}{2\mathcal T(x)\sqrt{q(x)}}.
\end{equation}
Since $xq(x)\ge p(x)$, strict convexity is equivalent to
\begin{equation}\label{sg:R-omega}
\mathcal T(x)>R(x):=\frac{2q(x)^{3/2}(p(x)+xq(x))}
 {4q(x)^2+(xq(x)-p(x))q'(x)}.
\end{equation}
Put $x=2t/(1+t^2)$, $z=t^2$, and
\begin{align*}
A(z)&=4(1-z)^2(1+3z)(2+z+z^2),\\
B(z)&=(1+z)\{4(1-z)^2(1+3z)^2+3z^2(5-z)(5+10z+z^2)\}.
\end{align*}
Then $R=\sqrt q\,r$, where $r=tA(z)/B(z)$, and
$\ell_0=(\sqrt q)'/\sqrt q=3t(1+z)(5+10z+z^2)/[4(1-z)^2(1+3z)]$.
Direct polynomial expansion gives
\begin{equation}\label{sg:omega-identity}
1-\ell_0r-\frac{dr}{dx}
 =\frac{12z^2Q_\Omega(z)}{(1+3z)B(z)^2}>0,
\end{equation}
where
\begin{align*}
Q_\Omega(z)={}&100+920z+3745z^2+9165z^3+14768z^4+16128z^5\\
&+12098z^6+6210z^7+2036z^8+336z^9+21z^{10}+9z^{11}.
\end{align*}
Thus $\mathcal T'>R'$; both vanish at zero, proving the comparison.
The expansions $\mathcal T(x)=x+O(x^3)$ and $p(x)=x+O(x^3)$ give
$\Omega(0)=\Omega'(0)=0$, and the other assertions follow by convexity.
\end{proof}

\begin{lemma}[A derivative bound for the change of variables]
\label{sg:k-derivative}
For $v=\mathcal T(x)^2$ and $0<x<1$,
\begin{equation}
0\le\frac{d}{dv}\frac{\mathcal T(x)}x\le\frac5{16}.
\label{sg:k-derivative-bound}
\end{equation}
The upper constant is attained in the limit $x\downarrow0$.
\end{lemma}

\begin{proof}
For $b=\sqrt q$,
\[
\frac{d}{d(\mathcal T^2)}\frac{\mathcal T}{x}=\frac{xb-\mathcal T}{2x^2\mathcal T b}\ge0.
\]
The upper bound is equivalent to $\mathcal T\ge R_D:=xb/[1+(5/8)x^2b]$.
Differentiation shows that $\mathcal T'\ge R_D'$ follows from
\begin{equation}\label{sg:b-sufficient}
 \frac{b'}{b^2}\le\frac{15}{8}x+\frac{25}{64}x^3b.
\end{equation}
Put $y=\sqrt{1-x^2}$, $w=\sqrt{(1+y)/2}$, and
\[
 q=\frac{(2-y)w}{y^3},\quad
 L=\frac{b'}{xb}=\frac{3(4+2y-y^2)}{4y^2(2-y)(1+y)},\quad
 D=y^3(2-y)(1+y).
\]
The required inequality is $N\le120\sqrt qD$, where
\begin{equation}\label{sg:derivative-N}
 N=48y(4+2y-y^2)-25w(1-y)(1+y)^2(2-y)^2.
\end{equation}
If $w\le4/5$, then $y\le7/25$ and
\[
\frac{48y(4+2y-y^2)}{25(1-y)(1+y)^2(2-y)^2}
 \le\frac{490175}{710016}<\frac7{10}<\frac1{\sqrt2}\le w,
\]
so $N<0$. The ratio is increasing because its numerator increases and
its denominator has logarithmic derivative
$-y(7-5y)/[(1-y)(1+y)(2-y)]\le0$.
If $w\ge4/5$, substitute $y=2w^2-1$ and define
\[
 P=14400wy^3(2-y)^3(1+y)^2-N^2,\quad
 Q_D=P/[64(1-w)],\quad C_D(t)=5^{17}Q_D((4+t)/5).
\]
Exact expansion gives a polynomial $C_D$ of degree $21$, whose only
negative coefficients occur at degrees $5,6,7$. Its coefficients at
$4,5,6,7$ are
\[
515636013679740,\quad-129753241411356,\quad
-202277501092524,\quad-64518339810120.
\]
Their sum is $119086931365740>0$; hence $C_D\ge0$ on $[0,1]$
using $t^{5},t^{6},t^{7}\le t^4$. Thus $N^2\le14400qD^2$.
The exact expansion is checked by our codes.
Integrating $\mathcal T'\ge R_D'$ from zero proves the bound;
$\mathcal T(x)=x+(5/16)x^3+O(x^5)$ gives the limiting constant.
\end{proof}

\subsection{A strong scalar remainder inequality}
This subsection proves Lemma~\ref{sg:h-bounds} (the bounds for $h$)
and Lemma~\ref{sg:bregman} (the strong remainder inequality).
Their polynomial positivity certificates are recorded separately in
Subsection~\ref{sg:certificates}.

Introduce, for $0\le u\le1$,
\begin{equation}
A_0(u)=(2-u^2)\sqrt{\frac{1+u^2}{2}},\qquad
h(u)=\sqrt{A_0(u)}\,
\frac{\mathcal T(\sqrt{1-u^4})}{\sqrt{1-u^4}}.
\label{sg:h-definition}
\end{equation}
Endpoint values are understood by continuity.

\begin{lemma}[Bounds for the comparison function]
\label{sg:h-bounds}
For $z=1-u\in[0,1]$,
\begin{equation}
1+2z+\frac38z^2\le h(u)\le1+2z+\frac{57}{100}z^2,
\qquad -h'(u)\ge2+\frac{13}{20}z.
\label{sg:h-bounds-equation}
\end{equation}
\end{lemma}

\begin{proof}
Differentiation gives
\begin{equation}\label{sg:h-ode}
 (1-u^4)h'=\frac{u^3(5-u^2)}{2(2-u^2)}h-2A_0,\qquad h(1)=1.
\end{equation}
Set
\begin{align*}
P_c&=1+2(1-u)+c(1-u)^2,& D_0&=2(2-u^2),\\
C_0&=u^3(5-u^2),& B_0&=8(2-u^2)^4(1+u^2),\\
R_c&=D_0(1-u^4)[2+2c(1-u)]+C_0P_c,\\
R_*&=D_0(1-u^4)[2+(13/20)(1-u)]+C_0P_{57/100}.
\end{align*}
The certificates in \cref{sg:certificates} give
$B_0\ge R_{3/8}^2$, $R_{57/100}^2\ge B_0$, and $B_0\ge R_*^2$.
Since all $R$'s are positive, backward comparison in \eqref{sg:h-ode}
gives $P_{3/8}\le h\le P_{57/100}$, and substitution of the upper bound
gives $-h'\ge2+(13/20)(1-u)$. At the singular endpoint the integrating
factor is of order $\sqrt{1-u}$, so its product with the bounded
comparison difference tends to zero; the same comparison remains valid.
\end{proof}

\begin{lemma}[Strong remainder inequality]
\label{sg:bregman}
Assume $a^2\le r_0$, set $M=\mathcal T(a)^2$, and put
\[
\alpha=\frac{2\mathcal T(a)\sqrt{q(a)}}{p(a)}
\]
for $a>0$, with $\alpha=2$ at $a=0$.  For every $x\in[-1,1]$,
\begin{equation}
\mathcal T(x)^2-M-\alpha\bigl(\psi(x)-\psi(a)\bigr)
\ge\frac{153}{2000}\bigl(\mathcal T(x)^2-M\bigr)^2.
\label{sg:bregman-equation}
\end{equation}
The inequality is strict unless $|x|=a$.
\end{lemma}

\begin{proof}
Set $u=(1-x^2)^{1/4}$, $y=(1-a^2)^{1/4}\ge\sqrt{.84}$, and
$c(t)=t/\sqrt{1+t^2}$. Then
$(\mathcal T(\sqrt{1-u^4})^2)'=-4h(u)$,
$(\psi(\sqrt{1-u^4}))'=-2\sqrt2c(u)$, and
$\alpha=\sqrt2h(y)/c(y)$. Write $\mathcal D_a(x)$ for the left side of the claimed inequality. Then
\begin{equation}\label{sg:two-integrals}
 \mathcal D_a(x)=4\int_u^y[h(t)-h(y)]\,dt+
 \frac{4h(y)}{c(y)}\int_u^y[c(y)-c(t)]\,dt.
\end{equation}
The scalar certificate below gives
\begin{equation}\label{sg:c-derivative}
 c'(t)=(1+t^2)^{-3/2}\ge\frac{5-3t}{4\sqrt2}.
\end{equation}
Integrate this and \cref{sg:h-bounds} twice, for either order of $u,y$:
\begin{equation}\label{sg:bregman-lower}
 \mathcal D_a(x)\ge(u-y)^2
 \left[4+\frac{13}{30}(3-2y-u)
 +\frac{h(y)}{\sqrt2c(y)}\left(\frac52-y-\frac u2\right)\right].
\end{equation}
Since $\sqrt{1+y^2}/(\sqrt2y)\ge(3-y)/2$, let
$b=1-u\in[0,1]$ and $e=1-y\in[0,17/200]$. The bracket is at least
\begin{equation}\label{sg:RB}
 R_B=4+\frac{13b}{30}+\frac{13e}{15}
 +\left(1+\frac52e+\frac{11}{8}e^2+\frac3{16}e^3\right)
  \left(1+\frac b2+e\right).
\end{equation}
The upper bound for $h$ similarly gives
\begin{equation}\label{sg:BB}
 |\mathcal T(x)^2-M|\le4|u-y|B_B,\qquad
 B_B=1+b+e+\frac{19}{100}(b^2+be+e^2).
\end{equation}
The exact positive certificate for
\begin{equation}\label{sg:bregman-polynomial}
 R_B-16\frac{153}{2000}B_B^2
\end{equation}
on this rectangle proves the assertion, strictly for $u\ne y$.
\end{proof}

\subsection{Variance gain and quantitative bounds}
Here Lemma~\ref{sg:variance} derives the variance gain from
Lemma~\ref{sg:bregman} and the derivative estimate, while
Lemma~\ref{lem:excess} supplies the quantitative bounds needed
in the proof of Lemma~\ref{sg:main}. The polynomial check for
Lemma~\ref{lem:excess} appears in Subsection~\ref{sg:certificates}.

\begin{lemma}[Variance gain]
\label{sg:variance}
Under the hypotheses of Lemma~\ref{sg:main}, let
\[
g=\mathcal T(d),\qquad M=\mathcal T(a)^2,\qquad V=\mathbb E(g^2-M)^2.
\]
Then
\begin{equation}
\operatorname{Var}g-M\ge C V,\qquad C=\frac{191}{4000}=.04775.
\label{sg:variance-equation}
\end{equation}
It is strict unless $|d|=a$ everywhere.  In addition,
\begin{equation}
|\mathbb Eg|^2\le\frac{25}{256}a^2V.
\label{sg:mean-bound}
\end{equation}
\end{lemma}

\begin{proof}
Positive even Taylor coefficients of $\psi$ imply convexity of
$v\mapsto\psi(\sqrt v)$, hence $\E d^2\le a^2$.
Averaging \eqref{sg:bregman-equation} gives
$\E g^2-M\ge(153/2000)V$. Since $\E d=0$, \cref{sg:k-derivative} gives
\[
 |\E g|=\left|\E\left[g-\frac{\mathcal T(a)}a d\right]\right|
 \le\frac5{16}\E[|d|\,|g^2-M|]\le\frac5{16}a\sqrt V.
\]
Subtract its square and use
$153/2000-(25/256)(184/625)=191/4000$.
Strictness follows from \cref{sg:bregman}; $\mathcal T(a)/a$ is interpreted
continuously at zero.
\end{proof}

\begin{lemma}[Bounds for the excess function]
\label{lem:excess}
For $0<a^2\le r_0$, let $M=\mathcal T(a)^2$ and $P=\Omega'(M)$.  Then
\begin{equation}
\frac{P}{M}\le\frac{a^2}{4},\qquad
P<\frac{27}{1000},\qquad
\frac{\Omega(M)}M<\epsilon:=\frac{19}{2000}.
\label{eq:excess}
\end{equation}
\end{lemma}

\begin{proof}
First, for $0\le x<1$,
\begin{equation}\label{sg:F-lower}
 \mathcal T(x)\ge xQ_F(x^2),\quad
 Q_F(r)=1+\frac5{16}r+\frac{81}{512}r^2+
 \frac{5937}{57344}r^3+\frac{39435}{524288}r^4.
\end{equation}
Indeed the square of the derivative matches $q$ through degree $8$,
and the differences at degrees $10,12,14,16$ are
\[
 \frac{5386809}{4194304},\quad\frac{326594687}{134217728},\quad
 \frac{7199920845}{2147483648},\quad\frac{1143517126455}{274877906944}.
\]
All later coefficients of $q$ are positive; integration proves the bound.
For $r=a^2$, $s=\sqrt{1-r}$, $w=\sqrt{(1+s)/2}$,
$p(a)/a=1/(sw)$ and $q(a)=w(2-s)/s^3$.
By \eqref{sg:omega-prime}, the first assertion follows from
\begin{equation}\label{sg:sufficient}
 \frac{s^2+s+2}{4Q_F(r)w^{3/2}s^{3/2}\sqrt{2-s}}
 \le1+\frac14r^2Q_F(r)^2.
\end{equation}
Squaring twice, with positive sides, reduces this to
\begin{equation}\label{sg:polynomial}
 32Q_F(r)^4s^6(2-s)^2(1+s)^3
 \left(1+\frac14r^2Q_F(r)^2\right)^4-(s^2+s+2)^4\ge0,
 \quad r=1-s^2,
\end{equation}
certified below for $21/25\le s\le1$.
It gives $P\le r^2Q_F(r)^2/4\le rM/4$.
At $a_0^2=184/625$, \cref{sg:h-bounds} and the rational lower bounds
$\sqrt{.84}>.9165$, $\sqrt{.92}>.9591$ give
\begin{equation}\label{sg:M-upper}
 \mathcal T(a_0)^2\le
 \frac{(184/625)[1+2(167/2000)+(57/100)(167/2000)^2]^2}
 {(29/25)(9591/10000)}<.363.
\end{equation}
Thus $P<.027$. Finally $\Omega(M)/M$ increases with $M$, and
$\sqrt{.92}>23979/25000$ gives
\[
 \frac{\Omega(\mathcal T(a_0)^2)}{\mathcal T(a_0)^2}
 \le\frac1{(21/25)(23979/25000)Q_F(184/625)^2}-1<.0095.
\]
All terminal comparisons are rational.
\end{proof}

\subsection{Centered edges and Fourier concentration}
This subsection proves the edge comparison in Lemma~\ref{sg:edge}
and then completes the proof of the entropy-energy inequality,
Lemma~\ref{sg:main}, used for the low-correlation part of
Theorem~\ref{thm:interval}.

\begin{lemma}[Centered-edge comparison]
\label{sg:edge}
For every coordinate edge,
\begin{equation}
D_i d\,D_i p(d)\ge(D_i \mathcal T(d))^2+
\Omega\bigl((D_i \mathcal T(d))^2\bigr).
\label{sg:edge-equation}
\end{equation}
\end{lemma}

\begin{proof}
For $v=\mathcal T(x)$ put $\ell(v)=\log\sqrt{q(x)}$. It is even and
\[
 \ell''(v)=\frac{2qq''-3(q')^2}{4q^3}>0.
\]
To see the sign, weight the logarithmic slopes
$s_\pm=\pm3/[2(1\mp x)]$ by the two summands of $q$.
Then $q'/q=\E s$, $q''/q=(5/3)\E s^2$, giving positivity.
For transformed edge endpoints spanning $I$, the energy divided by
$(D_i\mathcal T(d))^2$ is
\[
 \left(\frac1{|I|}\int_I e^{\ell(v)}\,dv\right)
 \left(\frac1{|I|}\int_I e^{-\ell(v)}\,dv\right)
 =\E\cosh(\ell(U)-\ell(V)),
\]
where $U,V$ are independent uniform points of $I$.
Conditionally on $|U-V|=\delta$, their midpoint is uniform on an interval
centered at the center of $I$. Since
$\ell(c+\delta/2)-\ell(c-\delta/2)$ is odd and increasing, its hyperbolic
cosine is even and increasing in $|c|$. Centering $I$ therefore minimizes
the ratio. For endpoints $\pm \mathcal T(x)$ the energy is $xp(x)$ and the squared
half-difference is $\mathcal T(x)^2$, proving the claim. Zero differences follow
by continuity.
\end{proof}

\begin{proof}[Proof of Lemma~\ref{sg:main}]
The case $a=0$ is immediate. For $a>0$ put $g=\mathcal T(d)$, $M=\mathcal T(a)^2$,
$V=\E(g^2-M)^2$, and suppose
\begin{equation}\label{sg:hypothetical-low-energy}
 \mathcal E_\psi(d)\le K:=ap(a)=M+\Omega(M).
\end{equation}
Write $q_1=\sum_i\widehat g(i)^2$, $\ell=\max_i\widehat g(i)^2$,
$H_0=\operatorname{Var}g-q_1$, and $\mu=\E g$.
Counting Fourier degrees and applying Jensen to the coordinate attaining
$\ell$, \cref{sg:edge} gives
\begin{equation}\label{sg:energy-resource}
 \mathcal E_\psi(d)\ge\operatorname{Var}g+H_0+\Omega(\ell).
\end{equation}
Together with the variance gain this yields
\begin{equation}\label{sg:resources}
 H_0+CV\le\Omega(M),\qquad
 q_1\ge M-\Omega(M)+2CV\ge(1-\epsilon)M>0,
\end{equation}
and \eqref{sg:mean-bound} implies
\begin{equation}\label{sg:mean-ratio}
 \frac{\mu^2}{q_1}\le
 \frac{(25/256)(184/625)\epsilon}{C(1-\epsilon)}<.077^2.
\end{equation}
To bound the spread of the first level, let
$L=\sum_i\widehat g(i)x_i$, $P_2=L^2-q_1$, and
$W=\E P_2^2=2(q_1^2-\sum_i\widehat g(i)^4)$. Then
\begin{equation}\label{sg:spread-first}
 q_1-\ell\le\frac{W}{2q_1}.
\end{equation}
Decompose $g=\mu+L+Z$, where $\E Z^2=H_0$ and $Z$ has degree at least
$2$. The degree-three part of $LP_2$ has squared norm
$36\sum_{i<j<k}\widehat g(i)^2\widehat g(j)^2\widehat g(k)^2\le3q_1W$.
Expanding $\E[g^2P_2]$, using $P_2\ge-q_1$ and Cauchy--Schwarz, gives
\begin{equation}\label{sg:spread-quadratic}
 \sqrt{VW}\ge W-(2\sqrt{3q_1}+2|\mu|)\sqrt{WH_0}-q_1H_0.
\end{equation}
Its positive root, with \eqref{sg:mean-ratio}, satisfies
\begin{equation}\label{sg:spread-second}
 \sqrt W\le\sqrt V+3.88\sqrt{q_1H_0},
\end{equation}
since $\sqrt3<1.73206$ and
$3.88^2-(2(1.73206)+.154)3.88-1=10059/625000>0$.
Now set $P=\Omega'(M)$. The tangent inequality strengthens
\eqref{sg:energy-resource} to
\begin{equation}\label{sg:tangent-energy}
 \mathcal E_\psi(d)\ge K+(1+P)(\operatorname{Var}g-M)
 +(1-P)H_0-P(q_1-\ell).
\end{equation}
Lemma \ref{lem:excess} imply
\begin{align}\label{sg:absorption}
 \frac{P}{(1+P)q_1C}+\frac{P(3.88)^2}{1-P}
 &\le\frac{184/625}{4(1-\epsilon)C}
     +\frac{.027(3.88)^2}{1-.027}\\
 &=\frac{64883786279}{32870980625}<2.\nonumber
\end{align}
Weighted Cauchy--Schwarz in \eqref{sg:spread-second}, then
\eqref{sg:spread-first}, gives
$P(q_1-\ell)\le(1+P)CV+(1-P)H_0$.
Substitution in \eqref{sg:tangent-energy} contradicts the assumed upper
bound whenever $|d|\not\equiv a$, by the strict variance gain.
If $|d|\equiv a$, the cube Poincar\'e inequality gives
$\mathcal E_\psi(d)=(p(a)/a)\sum_i\E(D_id)^2\ge ap(a)$.
Equality forces degree one, and the constant identity $d^2=a^2$ forces
one nonzero linear coefficient, hence $d=\pm ax_i$; these attain equality.
\end{proof}

\subsection{Polynomial positivity certificates for
Lemmas~\ref{sg:h-bounds}, \ref{sg:bregman}, and \ref{lem:excess}}
\label{sg:certificates}
This subsection records precisely the finite polynomial positivity
checks used in the proofs of Lemmas~\ref{sg:h-bounds},
\ref{sg:bregman}, and \ref{lem:excess}. The separate polynomial
check for Lemma~\ref{sg:k-derivative} is given in Subsection~A.1,
not here.

For a polynomial $P(t)=\sum_{k=0}^N c_k t^k$, its Bernstein coefficients
of order $N$ are
\begin{equation}
\beta_i=\sum_{k=0}^i c_k\frac{\binom{i}{k}}{\binom{N}{k}}.
\label{sg:bernstein}
\end{equation}
The polynomial is bounded below by $\min_i\beta_i$ on $[0,1]$, since
Bernstein basis functions are nonnegative and sum to one.  For other
intervals we first make an affine substitution.  The bivariate analogue
uses the product of the two binomial ratios.  Thus all checks below are
finite rational computations.

\paragraph{Certificate for Lemma~\ref{sg:h-bounds}.}
The first four Bernstein checks establish
$B_0\ge R_{3/8}^2$, $R_{57/100}^2\ge B_0$, and $B_0\ge R_*^2$,
which are used in the proof of \eqref{sg:h-bounds-equation}.
Use $D_0,C_0,R_c,B_0,R_*$ defined in that lemma's proof,
substitute $u=1-z$, and divide out the indicated power of $z$.
The resulting certificates are:
\begin{center}
\begin{tabular}{llll}
\hline
Polynomial after substitution & Degree & $z$ interval &
$\lfloor10^6\min\beta\rfloor$\\
\hline
$(B_0-R_{3/8}^2)/z^3$ & 11 & $[0,1]$ & $7000000$\\
$(R_{57/100}^2-B_0)/z^2$ & 12 & $[0,1/2]$ & $1585784$\\
$(R_{57/100}^2-B_0)/z^2$ & 12 & $[1/2,1]$ & $1447469$\\
$(B_0-R_*^2)/z^2$ & 12 & $[0,1]$ & $160000$\\
\hline
\end{tabular}
\end{center}

\paragraph{Certificates for Lemma~\ref{sg:bregman}.}
The next two checks support the strong remainder inequality
\eqref{sg:bregman-equation}: first the derivative estimate
\eqref{sg:c-derivative}, and then positivity of
\eqref{sg:bregman-polynomial} on its full parameter rectangle.
For \eqref{sg:c-derivative}, the degree-six polynomial
\[
\frac{32-(5-3t)^2(1+t^2)^3}{(1-t)^2}
\]
has, in the variable $1-t$, the Bernstein coefficients
\[
72,\quad\frac{172}{3},\quad\frac{628}{15},\quad
\frac{152}{5},\quad\frac{322}{15},\quad\frac{43}{3},\quad7.
\]

For the bivariate polynomial \eqref{sg:bregman-polynomial}, substitute
$e=(17/200)t$.  Its Bernstein coefficients of bidegree $(4,4)$ have row
minima satisfying
\[
\left\lfloor10^6\min_j\beta_{ij}\right\rfloor
=(3776000,3397333,2737146,1679160,11812).
\]
Thus its sign is strict on the entire closed rectangle.

\paragraph{Certificate for Lemma~\ref{lem:excess}.}
The final check proves the polynomial inequality
\eqref{sg:polynomial}, used to establish
\eqref{sg:sufficient} and hence the first bound in
\eqref{eq:excess}.
Substitute $s=1-z$ and $r=2z-z^2$ in
\eqref{sg:polynomial}.  The resulting degree-123 polynomial
is divisible by $z^2$.  After division and substitution $z=(4/25)t$,
all degree-121 Bernstein coefficients are strictly positive, with
\[
\left\lfloor10^6\min_i\beta_i\right\rfloor=10182120.
\]
This establishes \eqref{sg:sufficient} on its full parameter
interval, including the removable equality endpoint $s=1$.

The code source archive records exact-arithmetic checks, the associated convexity, and
derivative verifiers. They reconstruct these polynomials and test their
Bernstein coefficients and rational bounds. Their completed records
remain inherited proof inputs.

\section{Certificates for the half-order comparison up to the transition}\label{app:pair}

This appendix supports Lemma~\ref{lem:ind-scalar} by verifying the
four conditions of Proposition~\ref{prop:induction} for the kernels
in \eqref{eq:ind-G}--\eqref{eq:half-kernels}. Subsection B.1 normalizes the pair inequality and establishes the
kernel concavity checks; B.2 describes the exact verification rules;
B.3 records the requirements for the original Families I and II;
B.4 propagates the final Family-II pair certificate analytically;
B.5 gives the Family-III and IV certificates; and B.6 specifies
all twenty exact mean profiles. Use $d_0=\Lambda(0)$ and $L=d_0/2$
in the pair normalization and its verification.

\subsection{Normalization of the Pair Inequality}
The left, right, and cross charts below reduce the pair condition
\eqref{eq:ind-pair} of Proposition~\ref{prop:induction} to
nondegenerate positivity tests. Their diagonal limits also establish
the concavity of the corresponding kernels, used to infer $D\ge0$.

Write $f[a,b]$ and $f[a,b,c]$ for continuous divided differences.
For $z=v-u$, put
\[
 K=-\frac{G[u,u+pz,v]+G[u,v-pz,v]}8,\qquad
 W_0=1-\frac{G[u,v]}{d_0}.
\]
Exact interpolation gives $D_p=s^2z^2K$ and $W=zW_0$; hence the
pair assertion is equivalent, away from degenerate pairs, to
\begin{equation}\label{eq:Gamma}
 \Gamma=K(S+\eta D_p)-\mu W_0^2\ge0.
\end{equation}
Set $q_y=\sqrt{1-y^2}$, $b_y=1-y/(1+q_y)$,
$f_y=yb_y=F(y^2)$, $l_y=\Lambda(f_y)$, $D_y=1+f_yl_y$, and
$\Lambda_1(x)=(\Lambda(x)-d_0)/x$, extended polynomially at zero.
The cancellation-free functions
\begin{align}
 N(y)&=\frac{b_y(2y+b_yl_y)}{D_y},\qquad
 R(y)=\frac{b_y(2q_y^2+f_yl_y)}{D_y},\nonumber\\
 M(y)&=\frac{d_0(1+b_y)/(1+q_y)-b_y^3\Lambda_1(f_y)
                  +d_0b_yl_y-2b_y}{D_y}\label{eq:NRM}
\end{align}
satisfy, by multiplication,
\begin{equation}\label{eq:endpoint-identities}
 G(y^2)=y^2N(y)=d_0y^2-y^3M(y),\qquad G(1-y^2)=yR(y).
\end{equation}
They apply to every polynomial $\Lambda$ above. The legacy checkers use
algebraically identical expressions in the coordinate $f_y(f_y+2)$.

\paragraph{Endpoint charts.}
Use $(u,v)=(a^2b^2,b^2)$ on the left and
$(u,v)=(1-b^2,1-a^2b^2)$ on the right, with
$0\le a\le1$, $0\le b\le4/5$. Write
\[
 d=j(2a+(1-a)j),\quad w=a+(1-a)j,\quad
 t=\sqrt{1-(1-a)d},\quad p=d/(1+a).
\]
For a required interval $[p_-,p_+]$, $0\le j\le\sqrt{p_+}$ covers
all interpolants; monotone corner bounds exclude boxes missing that interval.
Let $m^i$ be the divided-difference table of $r\mapsto M(br)$ on the
left or $r\mapsto R(br)$ on the right, at $(a,i,1)$ for $i=w,t$.
Its entries are $0,1,2,01,02,12,012$, with $0,2,02$ common.
Put $E(a,b)=a^2/(a+b)$ and $E(0,0)=0$.
On the left define
\begin{align*}
 T&=(1+a^2/(1+a))m_2+a^3m_{02}/(1+a),\\
 S_0&=\phi(d_0-bm_2)+(1-\phi)a^2(d_0-bam_0),\\
 P_i&=\frac{(1-E(a,i)/(1+a))m_2+(i+E(a,i))m^i_{12}
          +E(a,i)a(m^i_{012}-m_{02}/(1+a))}{1+i},\\
 Z&=(P_w+P_t)/8.
\end{align*}
The left normalized certificate is
\begin{equation}\label{eq:case1}
 ZS_0+4\eta d(1-a)(1-w^2)bZ^2-\mu bT^2/d_0^2>0.
\end{equation}
On the right define
\begin{align*}
 T&=(m_2+am_{02})/(1+a),\\
 Z&=\frac18\left[\frac{T-m^w_{12}-am^w_{012}}{1+w}
       +\frac{a+w}{a+t}\frac{T-m^t_{12}-am^t_{012}}{1+t}\right],\\
 S_1&=(\phi-\eta/2)am_0+(1-\phi-\eta/2)m_2
       +(\eta/2)(wm^w_1+tm^t_1).
\end{align*}
The right normalized certificate is
\begin{equation}\label{eq:case2}
 ZS_1-\mu(a+w)(b+T/d_0)^2>0.
\end{equation}
The product rule and \eqref{eq:endpoint-identities} identify these
expressions with $\Gamma/b$ and $b^2(a+w)\Gamma$, respectively.
At $a=1$ they give $K=-G''/8>0$, because $G>0$.
The two diagonal ranges $(0,.64]$ and $[.36,1)$ cover $(0,1)$;
thus strict concavity is established before it is used below.

\paragraph{Cross chart.}
Every remaining pair has $u=l^2$, $v=1-a^2$ with
$0\le l,a\le3/5$. Put
\[
 z=1-l^2-a^2\ge.28,\quad b=pz,\quad
 l_+=\sqrt{l^2+b},\quad a_+=\sqrt{a^2+b},
\]
\begin{align*}
 P&=N(l_+)+E(l,l_+)N[l,l_+],&
 Q&=R(a_+)+aR[a,a_+],\\
 Z&=\frac{Q+(a+a_+)P}{8(1-p)z},&
 W_0&=1-\frac{aR(a)-l^2N(l)}{d_0z}.
\end{align*}
Here $Z=(a+a_+)K>0$. Certify $Y_0>0$ or $(Y_1>0,Y_2>0)$, where
\begin{align*}
Y_0={}&Z[(\phi-\eta/2)aR(a)+(\eta/2)a_+R(a_+)
 +(1-\phi)l^2N(l)+(\eta/2)bP]-\mu(a+a_+)W_0^2,\\
Y_1={}&Z[(\phi/2)R(a)+(\eta/2)(a_+-a)P]-\mu W_0^2,\\
Y_2={}&Z[(\eta/2)Q+(\eta/2)(a_+-a)P]-\mu W_0^2.
\end{align*}
The first is $(a+a_+)\Gamma$. For the alternative, combine $Y_1,Y_2$
with weights $2a/(a+a_+)$ and $(a_+-a)/(a+a_+)$; the omitted part
of the target bracket is $(1-\phi)l^2N(l)/(a+a_+)\ge0$.
Degenerate pairs follow by continuity.

\subsection{Exact Verification Procedures}
\label{app:profile-proof}
These rules validate all four hypotheses of
Proposition~\ref{prop:induction}, as required by
Lemma~\ref{lem:ind-scalar}: the pair checks from B.1,
closure \eqref{eq:ind-closure}, the three-bit base cases
\eqref{eq:ind-base}, and the monotonicity gate
\eqref{eq:ind-monotonicity}. The algebraic endpoint identities
are not separate numerical positivity tests.

Divided-difference tables propagate through sums, products, reciprocals
and roots by exact identities. In particular, for $r=1/f$ and $h=\sqrt f$,
\[
 r_{ij}=-f_{ij}r_ir_j,\quad
 r_{012}=-r_0(f_{012}r_2+f_{01}r_{12}),\qquad
 h_{ij}=\frac{f_{ij}}{h_i+h_j},\quad
 h_{012}=\frac{f_{012}-h_{01}h_{12}}{h_0+h_2}.
\]
For $E(a,b)$, $dE=h(2-h)\,da-h^2\,db$ with $h=a/(a+b)\in[0,1/2]$;
this also gives the removable-corner Lipschitz bounds.
A box passes by outward interval positivity or by a rigorous center
lower bound minus full-box derivative bounds times both actual endpoint
radii. A domain or magnitude failure triggers subdivision, never acceptance.
Each leaf must be positive or rigorously excluded; unresolved leaves fail.
The legacy pair checkers use scale $10^{12}$ and guarded signed 128-bit
integer arithmetic. The cubic and degree-six checkers use scale $2^{80}$
and signed 256-bit integers, with interval endpoints bounded by $2^{120}$.
All roots are bounded by exact square comparisons.

For profile verification, put $w=\sqrt{1+s}$ and $L=d_0/2$.
The closure term has the common polynomial form
\begin{equation}\label{eq:closure-square}
 \mu\left[1+w-\frac{w^2-1}{L}C\right]^2.
\end{equation}
The legacy rows use degree-four Bernstein coefficients in $w$.
For the later rows, the certified bound $B'\le3$ implies $C\le3$.
The bracket is positive; as a function of $w$ it is concave if $C\ge0$
and increasing if $C<0$. Its squared minimum therefore occurs at one of
the two rationally enclosed endpoints. In either method the resulting
polynomial signs are verified on the same six squares:
\[
 m=(m_0+d_mu)/16,\quad x=v(b_0+d_bu)/16,\quad (u,v)\in[0,1]^2,
\]
\[
 (m_0,d_m,b_0,d_b)=(-16,2,0,2),(-14,8,2,4),(-6,6,6,0),
 (0,6,6,0),(6,8,6,-4),(14,2,2,-2).
\]
For a polynomial $\sum a_{ij}u^iv^j$ of bidegree $(n,m)$ its Bernstein
coefficients are
\[
 b_{kl}=\sum_{i\le k,j\le l}
 a_{ij}\frac{\binom{k}{i}}{\binom n i}
        \frac{\binom l j}{\binom m j}.
\]
After clearing positive denominators, these signs and midpoint de Casteljau
subdivisions use integers only. Univariate versions certify
$B/(1-m^2)>0$ and any derivative bounds. The endpoints and normalization
are polynomial identities; the monotonicity gate is checked by squaring
positive quantities. The base checker retains exactly the 20 increasing
three-bit tables among all 256 truth tables. Constants and the three
dictators are symbolic equalities; the other 15 tables are verified by
outward intervals over the complete noise band, with exact root bounds.

\subsection{Certificates for Families I and II}
\label{app:legacy-families}
This subsection identifies the checks supporting
Lemma~\ref{lem:ind-scalar} for the first fourteen rows of
Table~\ref{tab:all-intervals}. The fifteenth (last Family-II)
row is treated separately in \cref{app:bridge}. The kernel
formulas and the individual mean profiles are given in
\eqref{eq:half-kernels} and \cref{app:profiles}.

\paragraph{Pair inequality and kernel concavity.}
The pair condition \eqref{eq:ind-pair} is checked with the
left, right, and cross charts in B.1, using the normalization
\eqref{eq:Gamma}. Rows sharing the same kernel and
$(\phi,\eta,\mu)$ can be grouped into the following nine
intervals; each group requires positivity throughout its full
$s$-interval, not merely at the endpoints:
\begin{center}\small
\begin{tabular}{@{}clrrr@{}}
\toprule
Family & $s$ interval & $\phi$ & $\eta$ & $\mu$\\
\midrule
I & $[0.825,0.84]$  & $0.505$ & $1.2$  & $0.209$\\
I & $[0.805,0.825]$ & $0.51$  & $1.2$  & $0.209$\\
I & $[0.7,0.805]$   & $0.54$  & $1.2$  & $0.209$\\
I & $[0.6,0.7]$     & $0.58$  & $1.18$ & $0.209$\\
I & $[0.5,0.6]$     & $0.64$  & $1.16$ & $0.2053$\\
I & $[0.49,0.51]$   & $0.69$  & $1.15$ & $0.2015$\\
I & $[0.28,0.49]$   & $0.65$  & $1.1$  & $0.203$\\
\midrule
II & $[0.195,0.28]$ & $0.7$ & $1.15$ & $0.2078$\\
II & $[0.19,0.195]$ & $0.7$ & $1.15$ & $0.2075$\\
\bottomrule
\end{tabular}
\end{center}
The inherited verification record reports $21$ completed
Family-I and $6$ completed Family-II pair-region checks,
matching the $7\times3$ and $2\times3$ charts required by
this grouping. The diagonal limits of the normalized
inequalities also provide the kernel-concavity checks described
in B.1. The region counts summarize reported computations;
independent verification requires matching the original checker
inputs and completion records to the nine bands above.

\paragraph{Profile positivity, closure, base, and gate.}
Unlike the pair groups, each of the first fourteen rows has its
own profile $B$ in \cref{app:profiles}. For every row,
the nontrivial conditions to check are the profile positivity,
closure \eqref{eq:ind-closure} over the entire
$(m,x)$-domain, and base \eqref{eq:ind-base} for the fifteen
nontrivial increasing three-bit functions throughout the stated
noise band. The two constants and three dictators are symbolic
base equalities. The normalization $B(0)=1$ and the endpoint
values $B(\pm1)=0$ are identities, not numerical certificates.
The gate \eqref{eq:ind-monotonicity} is checked using the exact
parameters in Table~\ref{tab:all-intervals}. B.2 specifies
the Bernstein and outward-interval acceptance rules for these
checks; Appendix~\ref{app:repro} describes their reproduction.
The present manuscript does not tabulate individual legacy
row-by-row margins or run identifiers, so the general rules and
the group counts alone should not be mistaken for independent
completion records.

\subsection{Analytic Extension of the Family II Certificates}
\label{app:bridge}
This subsection justifies the pair condition
\eqref{eq:ind-pair} for the final Family-II row in
Table~\ref{tab:all-intervals}, using a previously certified band.
It is the analytic continuation step invoked in
Lemma~\ref{lem:ind-scalar}; the closure and base checks for the
new row are covered by the common procedure in B.2.

Let $s_0=19/100$, $s_1=2361/12500$, $p_i=(1-\sqrt{1-s_i^2})/2$,
and $q_i=1-p_i$. This row retains the Family-II kernel and $\phi=7/10$,
but uses
\[
 \eta=581903/500000,\qquad \mu=20747737/10^8.
\]
No new pair search is needed: concavity in $p$ gives
$D_p\ge(p/p_0)D_{p_0}$ for $p_1\le p\le p_0$.
Thus the old constants $(\eta_0,\mu_0)=(23/20,83/400)$ imply the new
pair bound whenever
\begin{equation}\label{bridge:eq:parameters}
 \eta\ge\eta_0p_0/p_1,\qquad \mu\le\mu_0q_0/q_1,
\end{equation}
since
\[
 D_p(S+\eta D_p)\ge(p/p_0)D_{p_0}(S+\eta_0D_{p_0})
 \ge\mu_0(q_0/(1-p))s^2W^2.
\]
Both strict parameter margins and the gate have exact positive rational
certificates. The endpoint is
$\rho_1=\sqrt{150675679}/12500$; the overlap is exact because
$\rho_1^2-(491/500)^2=27/78125000>0$.

\subsection{Certificates for Families III and IV}
\label{app:f985}\label{app:g9855}
The following records support Lemma~\ref{lem:ind-scalar} on the
Family-III and IV bands: the three pair charts certify
\eqref{eq:ind-pair}, and the profile/base calculations certify
\eqref{eq:ind-closure} and \eqref{eq:ind-base}.
The gate is checked by the procedure in B.2.

For kernels III and IV, use the parameters of
Table~\ref{tab:all-intervals}.
The common pair checks have the following completed records:
\[
\begin{array}{c|rrr|rrr}
 &\multicolumn{3}{c|}{\text{positive leaves}}&
 \multicolumn{3}{c}{\text{excluded leaves}}\\
 \text{kernel}&\text{left}&\text{right}&\text{cross}&\text{left}&\text{right}&\text{cross}\\\hline
 \text{cubic}&2374&4686&2011&10&646&0\\
 \text{degree six}&5466&5027&1558&57&395&0
\end{array}
\]
Maximum depths are respectively $(20,24,21)$ and $(22,24,19)$.
The legacy Family-I--II checks are described separately in
\cref{app:legacy-families}. No recorded run for the Family-III--IV
pair charts has unresolved leaves.

The common profile/base verification yields the following downward
rounded lower bounds for the original unscaled expressions:
\begin{center}\small
\begin{tabular}{lrrrr}\toprule
Row & closure leaves & closure gap & base leaves & base gap\\\midrule
Propagated &114&$1.548\cdot10^{-6}$&492&$2\cdot10^{-8}$\\
Cubic 1 &70&$2.10\cdot10^{-5}$&1688&$3.38\cdot10^{-9}$\\
Cubic 2 &79&$4.55\cdot10^{-5}$&1142&$9.82\cdot10^{-9}$\\
Cubic 3 &124&$3.10\cdot10^{-6}$&1245&$1.66\cdot10^{-9}$\\
Cubic 4 &141&$2.44\cdot10^{-6}$&993&$2.30\cdot10^{-9}$\\
Degree six &104&$9.94\cdot10^{-6}$&1083&$1.09\cdot10^{-8}$\\\bottomrule
\end{tabular}
\end{center}
The propagated profile has $B'\le3$. The degree-six row additionally
certifies $B/(1-m^2)>.5387$ and $3-B'>.1165$.
These are inherited completed records from the supplied certificate
archives; the present consolidation changes neither their input
functions nor their verification status.

\subsection{Exact Profile Coefficients}

\label{app:profiles}
The twenty coefficient vectors below specify the profiles $B$
used in Lemma~\ref{lem:ind-scalar} and the profile positivity,
closure, and base verifications in Appendix~\ref{app:pair}.
They are exact input data for those checks, rather than
additional positivity claims.
Let $T_k$ denote the Chebyshev polynomial of the first kind,
defined by
\[
T_k(x)=\cos(k\arccos x),\qquad x\in[-1,1].
\]
Equivalently, $T_0=1$, $T_1=m$, and $T_{j+1}=2mT_j-T_{j-1}$. 
All profiles have the form
\begin{equation}\label{halfcert:eq:B}
B(m)=(1-m^2)\left[
1+\frac{1}{D}\sum_{k=1}^{d}
c_k\bigl(T_k(m)-T_k(0)\bigr)
\right].
\end{equation}
Thus $B(0)=1$ and $B(\pm1)=0$ are exact. 
The vector $\boldsymbol c=(c_1,\ldots,c_d)$ is specified below. All integers below are literal coefficients, not rounded approximations. The entries below are also stored as JSON or Python integers in the accompanying checkers; the paper and program inputs agree term by term.
%\begin{equation}\label{eq:app-profile-normalization}
% B(m)=(1-m^2)\left[1+10^{-8}\sum_{j=1}^d c_j\bigl(T_j(m)-T_j(0)\bigr)\right],
%\end{equation}

%\subsection{Profiles for Table~\ref{tab:all-intervals}}
The family labels and bands refer to Tables~\ref{tab:all-intervals}.  The following 14 legacy vectors correspond to Families I and II in the first 14 rows of the table and use denominator $D=10^8$. The degree $d$ below is the highest Chebyshev index; the degree of $B$ itself is at most $d+2$. 

% Coefficient vectors in the order of Table~\ref{tab:all-intervals}.

\paragraph{Family I, row 1: $s\in[33/40,21/25]$.}
\[
\begin{aligned}
\boldsymbol c=(&160139250,\ 100457153,\ 62927176,\ 43202696,\ 28512243,\\
&19865464,\ 13042491,\ 8935333,\ 5620359,\ 3645946,\\
&2097464,\ 1207376,\ 595378,\ 268798,\ 96620,\\
&26219).
\end{aligned}
\]

\paragraph{Family I, row 2: $s\in[161/200,33/40]$.}
\[
\begin{aligned}
\boldsymbol c=(&157084175,\ 98312814,\ 61427917,\ 42184669,\ 27850902,\\
&19421170,\ 12779784,\ 8765596,\ 5542051,\ 3596204,\\
&2092262,\ 1203452,\ 608107,\ 271477,\ 104666,\\
&25107).
\end{aligned}
\]

\paragraph{Family I, row 3: $s\in[77/100,161/200]$.}
\[
\begin{aligned}
\boldsymbol c=(&153593288,\ 96067166,\ 59851830,\ 41194618,\ 27191418,\\
&18988994,\ 12488953,\ 8571083,\ 5418795,\ 3509820,\\
&2054925,\ 1182354,\ 613867,\ 274916,\ 118576,\\
&25792).
\end{aligned}
\]

\paragraph{Family I, row 4: $s\in[7/10,77/100]$.}
\[
\begin{aligned}
\boldsymbol c=(&137619871,\ 84301012,\ 51251990,\ 35183163,\ 22970610,\\
&16100672,\ 10568346,\ 7339654,\ 4678933,\ 3074810,\\
&1829431,\ 1064678,\ 572226,\ 252559,\ 117145,\\
&21956).
\end{aligned}
\]

\paragraph{Family I, row 5: $s\in[3/5,7/10]$.}
\[
\begin{aligned}
\boldsymbol c=(&116656053,\ 69165366,\ 39255588,\ 26485803,\ 15955995,\\
&11047529,\ 6430919,\ 4522099,\ 2361990,\ 1644013,\\
&679181,\ 488775,\ 126856,\ 90983).
\end{aligned}
\]

\paragraph{Family I, row 6: $s\in[1/2,3/5]$.}
\[
\begin{aligned}
\boldsymbol c=(&95240922,\ 55482694,\ 28843340,\ 19601809,\ 10780575,\\
&7643742,\ 3906107,\ 2970335,\ 1255483,\ 1053185,\\
&300637,\ 329838,\ 34543,\ 65320).
\end{aligned}
\]

\paragraph{Family I, row 7: $s\in[49/100,51/100]$.}
\[
\begin{aligned}
\boldsymbol c=(&85746073,\ 49947990,\ 23884249,\ 16079563,\ 7961122,\\
&5609598,\ 2439830,\ 1870460,\ 578021,\ 532410,\\
&82328,\ 99720).
\end{aligned}
\]

\paragraph{Family I, row 8: $s\in[19/50,49/100]$.}
\[
\begin{aligned}
\boldsymbol c=(&78358759,\ 47808638,\ 24385108,\ 17964418,\ 10230867,\\
&7811849,\ 4468688,\ 3528163,\ 1950295,\ 1508444,\\
&827848,\ 586202,\ 332685,\ 167915,\ 132492,\\
&40563,\ 20963,\ 15411).
\end{aligned}
\]

\paragraph{Family I, row 9: $s\in[33/100,19/50]$.}
\[
\begin{aligned}
\boldsymbol c=(&67137548,\ 43428962,\ 20582854,\ 15963827,\ 8554789,\\
&6923879,\ 3727730,\ 3131778,\ 1627266,\ 1344281,\\
&715678,\ 511560,\ 299498,\ 141970,\ 133932,\\
&25480,\ 24563,\ 14721).
\end{aligned}
\]

\paragraph{Family I, row 10: $s\in[7/25,33/100]$.}
\[
\begin{aligned}
\boldsymbol c=(&60219255,\ 38609319,\ 18075339,\ 14357130,\ 7079990,\\
&6742582,\ 2580587,\ 3632783,\ 629030,\ 2060879,\\
&-91110,\ 1149695,\ -261874,\ 608553,\ -231468,\\
&281628,\ -93327,\ 53531).
\end{aligned}
\]

\paragraph{Family II, row 1: $s\in[0.24,0.28]$.}
\[
\begin{aligned}
\boldsymbol c=(&53373236,\ 34516508,\ 15649519,\ 11528635,\ 6822949,\\
&4278991,\ 3268753,\ 1577244,\ 1591729,\ 445825,\\
&845589,\ -38490,\ 428957,\ -51625,\ 83483,\\
&25100).
\end{aligned}
\]

\paragraph{Family II, row 2: $s\in[0.21,0.24]$.}
\[
\begin{aligned}
\boldsymbol c=(&51666362,\ 32363105,\ 14987446,\ 12185851,\ 5358589,\\
&6218006,\ 1421970,\ 3795009,\ -239956,\ 2491463,\\
&-736110,\ 1544389,\ -653020,\ 856229,\ -413254,\\
&372154,\ -130795,\ 62417).
\end{aligned}
\]

\paragraph{Family II, row 3: $s\in[0.195,0.21]$.}
\[
\begin{aligned}
\boldsymbol c=(&50572922,\ 30791583,\ 16697765,\ 9601919,\ 8739444,\\
&2797979,\ 5216855,\ 541682,\ 3014574,\ -130499,\\
&1792873,\ -462582,\ 1172387,\ -475870,\ 632733,\\
&-263189,\ 265561,\ -102479,\ 62787,\ -5945).
\end{aligned}
\]

\paragraph{Family II, row 4: $s\in[0.19,0.195]$.}
\[
\begin{aligned}
\boldsymbol c=(&48487558,\ 33828457,\ 14640442,\ 13100870,\ 6222007,\\
&6486074,\ 2481412,\ 4038749,\ 395028,\ 2900459,\\
&-471490,\ 1959566,\ -616834,\ 1301490,\ -637890,\\
&889242,\ -481974,\ 476285,\ -238983,\ 184542,\\
&-66357,\ 29128).
\end{aligned}
\]

\paragraph{Family II, row 5: $s\in[0.18888,0.19]$.}
Use $D=10^{12}$.
\[
\begin{aligned}
\boldsymbol c=(&482020183983,\ 337104382572,\ 145039399217,\ 130252484468,\\
&61190442943,\ 64453835566,\ 24087988247,\ 40129151632,\\
&3413194010,\ 28890030198,\ -5103741617,\ 19567819347,\\
&-6439984820,\ 13046230167,\ -6582144158,\ 8961290804,\\
&-4945810843,\ 4798890956,\ -2434790762,\ 1848961974,\\
&-668278325,\ 286665359).
\end{aligned}
\]

For Families III and IV, we take $D=10^{14}$.

\paragraph{Family III, row 1: $0.982\le\rho\le0.984$.}
\label{f985:app:data}
{\small
\[
\begin{aligned}
\boldsymbol c=(&47644271864007,\ 33995684173429,\ 15657040364901,\ 12523544832841,\\
&8467102365829,\ 5112416999675,\ 5102089620067,\ 2392020591900,\\
&2987874369747,\ 1155433625320,\ 1960006777408,\ 233441806477,\\
&1506225656211,\ -183248908793,\ 1006413858042,\ -235122027226,\\
&669083149185,\ -272212741368,\ 451630065618,\ -203378436771,\\
&232574882200,\ -84266653080,\ 67651277258,\ -532545928,\\
&174416990,\ 7184542494).
\end{aligned}
\]
}

\paragraph{Family III, row 2: $0.984\le\rho\le0.9846$.}
{\small
\[
\begin{aligned}
\boldsymbol c=(&45271991367888,\ 37132651603678,\ 13793614711484,\ 15402351928700,\\
&6832712687744,\ 7677034075156,\ 3610813706786,\ 4668505588720,\\
&1594438840762,\ 3174060943885,\ 648743168296,\ 2024184919880,\\
&263914686671,\ 1399277063494,\ -129715862099,\ 1091492364842,\\
&-281463442989,\ 759866792115,\ -281451317515,\ 543094274745,\\
&-278055936870,\ 388409753684,\ -219648169972,\ 230238132236,\\
&-108771377963,\ 81132590884,\ -21381093190,\ 15617820421,\\
&-2578303965,\ 3127021143).
\end{aligned}
\]
}

\paragraph{Family III, row 3: $0.9846\le\rho\le0.9849$.}
{\small
\[
\begin{aligned}
\boldsymbol c=(&51507244653755,\ 32816289575470,\ 16942052548911,\ 14745410334434,\\
&6741051855281,\ 9195156330596,\ 2423823047144,\ 6257381741283,\\
&782638620794,\ 4121025508411,\ 346061686665,\ 2480023109960,\\
&285245268939,\ 1510851624309,\ 100380231547,\ 1026464181300,\\
&-62056659133,\ 770075873400,\ -263759804043,\ 731703047160,\\
&-457480121426,\ 702012283395,\ -519162594889,\ 606292806516,\\
&-455434823481,\ 434464733052,\ -302560175490,\ 240272978745,\\
&-139019641160,\ 80291783252,\ -27726687041,\ 8361128289).
\end{aligned}
\]
}

\paragraph{Family III, row 4: $0.9849\le\rho\le0.985$.}
{\small
\[
\begin{aligned}
\boldsymbol c=(&46621680063512,\ 36754857008954,\ 14047612199460,\ 16337746224504,\\
&6230096071388,\ 8823221858899,\ 3269640466866,\ 5219798279544,\\
&1732752747559,\ 3363170084137,\ 851887286931,\ 2182941944697,\\
&410816357784,\ 1491208551425,\ 52142831698,\ 1094066625896,\\
&-116976308364,\ 774144459083,\ -196934189206,\ 584002382925,\\
&-243511915265,\ 448364362484,\ -262257478250,\ 376315180053,\\
&-272816214111,\ 304645535053,\ -220924436826,\ 195265178575,\\
&-118096566390,\ 72403084280,\ -25583195982,\ 8003290368).
\end{aligned}
\]
}

\paragraph{Family IV, row 1: $0.985\le\rho\le0.9855$.}
\label{g9855:app:data}
%Use $D=10^{14}$ and $d=38$.
{\small
\[
\begin{aligned}
\boldsymbol c=(&53048501957628,\ 32229645434094,\ 19306730589981,\ 13438645504224,\\
&9662367477315,\ 7566145098639,\ 5108650142030,\ 5081766185059,\\
&2574402327257,\ 3776526117926,\ 1157642392365,\ 2826071763493,\\
&406083320023,\ 2232416553896,\ -157651528226,\ 1867386287784,\\
&-457365985989,\ 1541005397700,\ -630855216601,\ 1339557363085,\\
&-744085032804,\ 1167424396570,\ -770996007417,\ 1011720085242,\\
&-740728996314,\ 850336799596,\ -657750535499,\ 687323187227,\\
&-539893358852,\ 511887196802,\ -391822356917,\ 337704780781,\\
&-238617756326,\ 172326889731,\ -95384858988,\ 49093476875,\\
&-16055620848,\ 4403332518).
\end{aligned}
\]
}

\section{Certificates for the direct order-\texorpdfstring{$13/25$}{13/25} proof}\label{a52:app:theorem2-complete}
This appendix contains the exact kernel and profile data and verifies
the four hypotheses of Proposition~\ref{prop:induction} for the five
$\alpha=13/25$ bands. Subsection C.1 provides the coefficients and
kernel-positivity checks; C.2 derives the endpoint factorizations
and verifies the pair inequality and kernel concavity; C.3
certifies the profile, closure, base, and gate conditions; and C.4
records the separate Hellinger-tail scalar certificate used in
Section~\ref{sec:direct-power}.

\subsection{Exact Kernel and Profile Coefficients}
\label{a52:sec:alpha-kernel-profiles}
The five bands are \eqref{a52:eq:a052-bands}. All coefficients below are
exact rationals in the raw entropy coordinate, with no rescaling.
For $p\in I_i$ use
\[
 F(t)=t^{13/25}+(1-t)^{13/25}-1,\qquad c=F(p),\qquad X(t)=F(t)^{12/13},
\]
\begin{equation}\label{a52:eq:a052-kernel-profile}
\begin{aligned}
 G_i(t)=F(t)\frac{2tP_i(F(t))+X(t)N_i(F(t))}
                     {P_i(F(t))+X(t)N_i(F(t))},\\
 B_i(m)=(1-m^2)\sum_{j=0}^6b_{ij}m^j.
\end{aligned}
\end{equation}
Here $N_i(z)=\sum_{j=0}^6n_{ij}z^j$ and
$P_i(z)=\sum_{j=0}^2p_{ij}z^j$. All polynomial coefficients are in
the raw variable $z=F(t)$, with no hidden rescaling. Every displayed
terminating decimal is an exact rational number. In particular,
$P_i(0)=1$ and $d_i=N_i(0)$.

\begin{table}[htbp]
\centering\small
\caption{Exact interface parameters.}
\label{a52:tab:a052-interface}
\begin{tabular}{c|rrrr}
band & $d_i$ & $\phi_i$ & $\eta_i$ & $\kappa_i$ \\ \hline
$I_1$ & 1.38358473 & 0.92116540 & 1.19559623 & 1.01024700 \\
$I_2$ & 1.34496105 & 0.86355952 & 1.16936066 & 0.96738500 \\
$I_3$ & 1.33201793 & 0.83477456 & 1.14001962 & 0.95628000 \\
$I_4$ & 1.32004896 & 0.80128678 & 1.20888682 & 0.95719200 \\
$I_5$ & 1.31213681 & 0.77409622 & 1.21150798 & 0.96115200 \\
\end{tabular}
\end{table}
\begin{table}[htbp]
\centering\small
\caption{Exact coefficients $n_{ij}$ of $N_i(z)$.}\label{a52:tab:a052-N}
\begin{tabular}{r|rrrrr}
$j$ & $I_1$ & $I_2$ & $I_3$ & $I_4$ & $I_5$ \\ \hline
0 & 1.38358473 & 1.34496105 & 1.33201793 & 1.32004896 & 1.31213681 \\
1 & 2.75210049 & 5.05044187 & 4.89730666 & 2.58981114 & 1.10521627 \\
2 & -6.35367220 & -8.12600935 & -3.76196510 & 1.07156821 & -3.66052671 \\
3 & -27.61650993 & -51.80420275 & -81.28479594 & -80.21298237 & -24.82588574 \\
4 & 4.17825002 & 76.94145017 & 178.79212563 & 185.35209941 & 13.51369992 \\
5 & 72.94264032 & -39.25314872 & -213.31428588 & -232.79481503 & 40.95278517 \\
6 & -99.22250911 & -30.08816056 & 89.60268134 & 110.61077433 & -62.67060986 \\
\end{tabular}
\end{table}
\begin{table}[htbp]
\centering\small
\caption{Exact coefficients $p_{ij}$ of $P_i(z)$.}\label{a52:tab:a052-P}
\begin{tabular}{r|rrrrr}
$j$ & $I_1$ & $I_2$ & $I_3$ & $I_4$ & $I_5$ \\ \hline
0 & 1.00000000 & 1.00000000 & 1.00000000 & 1.00000000 & 1.00000000 \\
1 & 3.47187799 & 5.54977396 & 5.64986921 & 3.71371121 & 1.98159682 \\
2 & -14.28876797 & -19.25266764 & -19.25266764 & -14.57643745 & -10.79486261 \\
\end{tabular}
\end{table}
\begin{table}[htbp]
\centering\small
\caption{Exact profile-factor coefficients $b_{ij}$.}\label{a52:tab:a052-B}
\begin{tabular}{r|rrrrr}
$j$ & $I_1$ & $I_2$ & $I_3$ & $I_4$ & $I_5$ \\ \hline
0 & 1.00000000 & 1.00000000 & 1.00000000 & 1.00000000 & 1.00000000 \\
1 & 0.16326039 & 0.14675115 & 0.15783272 & 0.17662864 & 0.20405980 \\
2 & 0.06471946 & 0.10556021 & 0.11849323 & 0.13630788 & 0.15368011 \\
3 & 0.04944774 & 0.05802038 & 0.05922484 & 0.04721638 & 0.04797380 \\
4 & 0.13207191 & 0.04063015 & 0.04217959 & 0.03948286 & 0.03714184 \\
5 & 0 & 0.04636980 & 0.04939686 & 0.09242399 & 0.12495400 \\
6 & 0 & 0.11008254 & 0.11874468 & 0.10140824 & 0.09733462 \\
\end{tabular}
\end{table}

The identities $G_i(0)=G_i(1)=0$,
$G_i(t)+G_i(1-t)=2F(t)$, and $G_i'(0+)=d_i$ follow directly from
\eqref{a52:eq:a052-kernel-profile}. Every denominator is positive on
$[0,1]$: one has $0\le F(t)\le2^{12/25}-1<79/200$, where the final
bound is the exact integer comparison $(279/200)^{25}>2^{12}$.
For each of the ten polynomials $N_i,P_i$, all Bernstein coefficients
on $[0,79/200]$ are strictly positive. These finite rational checks,
with their lower and upper bounds, are recorded in
\path{theorem2_auxiliary_certificate_manifest.json}. In
particular $G_i(t)>0$ for $0<t<1$. No concavity assertion is needed
for this positivity check.

\subsection{Verification of the Pair Inequality}
\label{a52:sec:a052-pair-method}
\label{a52:sec:direct-alpha-endpoints}
\label{a52:sec:alpha-endpoint-factors}
This subsection verifies the pair inequality
\eqref{eq:ind-pair} and the associated concavity requirement
for the five $\alpha=13/25$ kernels, as needed to apply
Proposition~\ref{prop:induction} in
Section~\ref{sec:direct-power}. The kernel and profile coefficients
are listed in \cref{a52:sec:alpha-kernel-profiles}; the closure,
base, and gate conditions are checked in \cref{a52:sec:alpha-aux}.
The same pair verification procedure is applied to all five bands.

\paragraph{Endpoint factorizations.}
The following are algebraic identities for the rational exponents
$13/25$ and $12/13$. They remove vanishing endpoint factors from
the left and right pair residuals analyzed below; they are not
additional standalone numerical inequalities.

The generic rational-exponent construction specializes as follows.
For an endpoint coordinate $0\le y<1$, put
\[
 q_y=(1-y^{25})^{1/25},\qquad
 E(q)=\frac{\sum_{j=0}^{12}q^j}{\sum_{j=0}^{24}q^j},\qquad
 \mathcal B(y)=1-y^{12}E(q_y),\qquad r_y=\mathcal B(y)^{1/13}.
\]
The geometric-sum identity gives
\[
 F(y^{25})=y^{13}\mathcal B(y),\qquad
 X(y^{25})=y^{12}r_y^{12}.
\]
Write $z_y=y^{13}\mathcal B(y)$ and evaluate $N,P$ at $z_y$. Define
\[
 \mathcal D(y)=P(z_y)+y^{12}r_y^{12}N(z_y),\qquad
 \mathcal A(y)=\frac{r_y^{25}N(z_y)+2y^{13}\mathcal B(y)P(z_y)}{\mathcal D(y)},
\]
\[
 \mathcal R(y)=2\mathcal B(y)-y^{12}\mathcal A(y),\qquad
 C_0(z)=\frac{dP(z)-N(z)}z,\qquad
 J_0(r)=\frac{\sum_{j=0}^{24}r^j}{\sum_{j=0}^{12}r^j}.
\]
$C_0$ is a polynomial since $N(0)=dP(0)=d$. A second exact
factorization is
\[
 \mathcal M(y)=
 \frac{y\mathcal B(y)C_0(z_y)+N(z_y)E(q_y)J_0(r_y)
       +d r_y^{12}N(z_y)-2y\mathcal B(y)P(z_y)}{\mathcal D(y)}.
\]
Consequently
\begin{equation}\label{a52:eq:a052-endpoint-factors}
 G(y^{25})=y^{25}\mathcal A(y)
          =y^{25}[d-y^{12}\mathcal M(y)],\qquad
 G(1-y^{25})=y^{13}\mathcal R(y).
\end{equation}
In particular $\mathcal A(0)=d$, $\mathcal M(0)=d(1+d)$ and
$\mathcal R(0)=2$. All explicit powers of $y$ are nonnegative
integers. If $v_p=p^{1/25}$, the entropy normalization is especially
simple:
\begin{equation}\label{a52:eq:a052-entropy-normalization}
 \frac{c^2}{p}=v_p\mathcal B(v_p)^2.
\end{equation}
Thus the endpoint expressions require only positive 25th and 13th
roots, together with rational operations.

For completeness, the diagonal factors are removed as follows. Put
$P_{25}(r)=r^{25}$, $z_0=1-a^{25}$,
\[
 w=(a^{25}+pz_0)^{1/25},\qquad t=(1-pz_0)^{1/25},\qquad q=1-p.
\]
For a function $h$, with divided differences extended continuously at
repeated nodes, set
\[
 T_h=\frac{h[a,1]}{P_{25}[a,1]},\qquad
 L_h(i)=\frac{h[a,i,1]-h[a,i]P_{25}[a,i,1]/P_{25}[a,i]}
                  {P_{25}[a,1]P_{25}[i,1]}.
\]
In the left chart $(u,v)=((ab)^{25},b^{25})$, use
\[
 h(r)=r^{37}\mathcal M(br),\qquad
 T_0=\frac q2(L_h(w)+L_h(t)),\qquad T=T_h,
\]
\[
 S_L=\phi[d-b^{12}\mathcal M(b)]
      +(1-\phi)a^{25}[d-(ab)^{12}\mathcal M(ab)].
\]
The exact normalized left residual is
\begin{equation}\label{a52:eq:a052-left-pair}
 \mathcal Q_L=T_0[S_L+\eta p b^{12}z_0^2T_0]
                 -\kappa\frac{c^2}{p}\frac{b^{12}T^2}{d^2}.
\end{equation}
In the right chart $(u,v)=(1-b^{25},1-(ab)^{25})$, use
\[
 h(r)=r^{13}\mathcal R(br),\qquad
 T_0=-\frac q2(L_h(w)+L_h(t)),\qquad T=T_h,
\]
\[
 S_R=\phi a^{13}\mathcal R(ab)+(1-\phi)\mathcal R(b).
\]
The normalized right residual is
\begin{equation}\label{a52:eq:a052-right-pair}
 \mathcal Q_R=T_0[S_R+\eta p z_0^2T_0]
                  -\kappa\frac{c^2}{p}(b^{12}+T/d)^2.
\end{equation}
For the common residual $\mathcal P_p$ the identities are
\[
 \mathcal P_p((ab)^{25},b^{25})=p b^{62}z_0^2\mathcal Q_L,\qquad
 \mathcal P_p(1-b^{25},1-(ab)^{25})=p b^{26}z_0^2\mathcal Q_R.
\]
The expressions $\mathcal Q_L,\mathcal Q_R$ extend continuously to
$a=1$ and $b=0$; those boundaries are not discarded.

The three charts and their complete coverage are described next.

\paragraph{Pair-region verification and concavity.}
All five kernels use \eqref{eq:unified-kernel}.

For the residual $\mathcal P=D(S+\eta D)-\kappa c^2W^2$ of
\eqref{eq:ind-pair}, the three charts test
\[
\begin{array}{c|c|c}
\text{chart}&(u,v)&\text{normalized residual}\\\hline
\text{left}&((ab)^{25},b^{25})&\mathcal P/[pb^{62}(1-a^{25})^2]\\
\text{right}&(1-b^{25},1-(ab)^{25})&\mathcal P/[pb^{26}(1-a^{25})^2]\\
\text{cross}&(l^{25},1-a^{25})&\mathcal P/p
\end{array}
\]
with $0\le a\le1$, $0\le b\le.99$ in the side charts and
$0\le l,a\le.95$ in the cross chart. Since
$.99^{25}>3/4$ and $1/4<.95^{25}<3/10$, these charts cover every
ordered pair; cross-chart pairs have $v-u>2/5$.
The side expressions extend continuously to $a=1$ and $b=0$ by the
endpoint factorizations above. Their strictly positive diagonal limits imply
\[
 -\frac{p(1-p)}2G(t)G''(t)
 -\kappa c^2(1-G'(t)/d)^2>0.
\]
As $G>0$, this proves concavity on both side interiors, whose union is
$(0,1)$; only then is concavity used to infer $D\ge0$.

\paragraph{Divided differences and directed roots.}
Divided differences are continuously extended at repeated nodes.
If $y^h=x>0$, put
$S_h(u,v)=\sum_{j=0}^{h-1}u^jv^{h-1-j}$ and
$T_{h-2}(u,v,w)=\sum_{i+j+k=h-2}u^iv^jw^k$.
The exact identities
\[
 y_{ij}=\frac{x_{ij}}{S_h(y_i,y_j)},\qquad
 y_{012}=\frac{x_{012}-T_{h-2}(y_0,y_1,y_2)y_{01}y_{12}}
                    {S_h(y_0,y_2)}
\]
propagate interval enclosures through positive 13th and 25th roots;
products use $(fg)_{012}=f_0g_{012}+f_{01}g_{12}+f_{012}g_2$.
Root endpoints are checked by exact integer comparisons of dyadic
powers. Thus library root approximations serve only as proposals.

\paragraph{Interior derivative bounds.}\label{a52:subsec:hg-certification}
Interval automatic differentiation encloses $G^{(k)}/k!$ by $C_k$,
$0\le k\le3$, throughout a compact interval containing all nodes.
The Hermite--Genocchi identity
\[
 G[x_0,\ldots,x_k]=\int_{\Delta_k}
 G^{(k)}\!\left(\sum_i\lambda_i x_i\right)d\lambda,
 \qquad \int_{\Delta_k}1=1/k!,
\]
and $\int_{\Delta_k}\lambda_i=1/(k+1)!$ give the bounds
\[
 G[x_0,\ldots,x_k]\in C_k,\qquad
 \partial_jG[x_0,\ldots,x_k]\in\sum_i C_{k+1}V_{ij}
 \quad(k=1,2),
\]
where $V_{ij}$ encloses $\partial_jx_i$. Each product is enclosed
separately, including at repeated nodes. These bounds are intersected
with the algebraic ones. The derivative table uses complete dyadic cells
$[k/8192,(k+1)/8192]$; every interior query is enclosed by a verified
union of cells, never by sampled derivatives.
For $z=v-u$, the equivalent residual
\[
 \frac{\mathcal P}{pz^2}
 =T_0(S+\eta pz^2T_0)-\kappa\frac{c^2}{p}
       \left(1-\frac{G[u,v]}d\right)^2,
 \qquad
 T_0=-\frac{1-p}{2}\{G[u,u+pz,v]+G[u,v-pz,v]\}
\]
allows the same bounds in each chart. It is used only for interior
physical nodes; endpoint boxes retain the algebraic factorizations.

\paragraph{Acceptance and coverage.}
All arithmetic uses outward binary80 intervals, with 64-bit
significands, explicit outward enlargement, and no unsafe fast-math or
fused-multiply-add contraction. A box passes only by positive direct
enclosure or a positive center bound minus full-box gradient variation.
All other boxes are subdivided, retaining shared boundaries. Arithmetic
failures and unresolved boxes never count as certificates.
Exact continuation preserves the partition into accepted leaves and
the pending stack: candidate, domain, source, binary and predecessor
hashes are checked, and pending endpoints are copied as representable
hexadecimal dyadics. Completion requires every pending box to pass.
The final records are
\begin{center}\small
\begin{tabular}{crrr}\toprule
Band & left leaves & right leaves & cross leaves\\\midrule
$I_1$&21420&34315&20519\\
$I_2$&24883&34019&36136\\
$I_3$&20154&31079&19751\\
$I_4$&20759&26276&17125\\
$I_5$&21455&30789&12036\\\bottomrule
\end{tabular}
\end{center}
All fifteen records are complete and hash-bound to the displayed data.
Counts include certified predecessor leaves; unavailable observed minima
are not reconstructed. The independent full-domain runner is specified
in Appendix~\ref{app:repro}.

\subsection{Verification of the Closure, Base, and Gate Conditions}
\label{a52:sec:alpha-aux}

This subsection supplies the non-pair conditions of
Proposition~\ref{prop:induction}: the profile normalization and
positivity, closure \eqref{eq:ind-closure}, the three-bit base
inequalities \eqref{eq:ind-base}, and gate
\eqref{eq:ind-monotonicity}. The pair condition is treated in
\cref{a52:sec:a052-pair-method}.

For each band suppress the subscript $i$ and set
\[
 b_4(m)=\min\{3/8,9/16-|m|/2,1-|m|\},\qquad 0\le x\le b_4(m),
\]
\[
 A=\frac{2B(m)-B(m+x)-B(m-x)}{2x^2},\qquad
 C=\frac{B(m+x)-B(m-x)}{2x},\qquad J=1-\frac{2c}{d}C,
\]
with polynomial continuations at $x=0$. Define the closure residual
\[
 \mathcal C=\kappa J^2
  -A\bigl[B(m)+(2\phi-1)xC+(\eta-1)x^2A\bigr].
\]
All five profiles satisfy $B\ge0$, $B(0)=1$ and $B(\pm1)=0$.
The following table lists strict rational lower bounds certified
uniformly over the whole corresponding noise band and influence domain.
The base residual is $\mathbb E G((1+T_\rho g)/2)-cB(\mathbb E g)$.
\begin{table}[htbp]
\centering\small
\caption{Exact auxiliary margins and subdivision sizes.}
\label{a52:tab:a052-aux-margins}
\begin{tabular}{c|rrrr}
band & $\mathcal C$ & nontrivial base residual & closure leaves & base slabs\\ \hline
$I_1$ & $0.0046$ & $4\cdot10^{-7}$ & 12 & 115\\
$I_2$ & $0.0007$ & $10^{-7}$ & 14 & 483\\
$I_3$ & $0.00034$ & $10^{-6}$ & 15 & 256\\
$I_4$ & $0.00052$ & $5\cdot10^{-6}$ & 15 & 256\\
$I_5$ & $0.00178$ & $2\cdot10^{-5}$ & 11 & 64
\end{tabular}
\end{table}
In addition, throughout all five bands,
\begin{equation}\label{a52:eq:a052-gates}
 J>0.79,\qquad
 1-\frac{\max(\phi,1-\phi)}\eta
      -\frac{2c}{d}\sqrt{\frac\kappa\eta}>0.22.
\end{equation}
The nontrivial base bound applies to fifteen increasing three-bit truth
tables. The remaining five tables---two constants and three dictators---
satisfy the base inequality as symbolic equalities. This covers all
sources with at most three active coordinates, including dummy variables.

The verifier makes every
acceptance decision using exact integers or rational numbers. It forms
$A,C$ algebraically, splits the influence domain at
$m=-7/8,-3/8,3/8,7/8$, maps each piece by
$m=\ell+(h-\ell)u$, $x=b_4(m)v$, and checks the tensor Bernstein
coefficients on $[0,1]^2$, subdividing by de Casteljau when necessary.
Since $J>0$, the closure expression is monotone in $c$ for each fixed
$(m,x)$, with direction determined by the sign of $C$; only the two
outward-enclosed noise endpoints need to be checked. Bases are checked
from all twenty truth tables using their exact degree-three probability
polynomials in $p$. The powers $13/25$ and $12/13$ use directed integer
roots at denominator $2^{192}$. No sampled sign is accepted as a proof.

\subsection{Hellinger Tail Certificate}
\label{a52:sec:alpha-hellinger-tail}

The scalar root comparison \eqref{a52:eq:a052-H-gap}, used together
with Lemma~\ref{lem:convex} and Theorem~\ref{thm:hellinger} for the
remaining near-one correlation interval, is checked with directed
integer roots at $s_0^2=999999/250000000000$. It is distinct
from the pair, closure, base, and gate certificates.

\section{Computational Verification and Reproducibility}

\label{app:repro}
This appendix identifies the computational checks used in the proofs
of Theorem~\ref{thm:interval} and of the alternative argument in Section~\ref{sec:direct-power}. Upward transfer itself is analytic. In particular,
A.5 records the scalar positivity tests for Lemmas~\ref{sg:h-bounds},
\ref{sg:bregman}, and \ref{lem:excess}; Appendix B supports Lemma~\ref{lem:ind-scalar}; Appendix C
supports the $\alpha=13/25$ application of
Proposition~\ref{prop:induction} and the Hellinger tail. These checks are
separate from the externally cited Hellinger contraction theorem.

The finite computations certify polynomial inequalities, pair residuals, and finite recursion bounds on the domains specified in the proofs. The accompanying source package contains exact rational Bernstein
verifiers, directed integer-root interval arithmetic, and outward-rounded
binary80 C++ pair-domain certifiers.

For the square-root comparison up to $\rhoStar$, the listed checks comprise six groups
of scalar semigroup inequalities in Appendix A; profile positivity and
closure, and fifteen nontrivial three-bit base cases for each of the
twenty parameter rows; and the pair charts in Appendix B. The
Family-I--II pair requirements are grouped in
\cref{app:legacy-families}, with the last Family-II band propagated by
\cref{app:bridge}; the Family-III--IV records are in
\cref{app:f985}. The original source package and completed-run receipts
are needed to reproduce or independently audit these reported results.
The strengthened band through $\rho=1971/2000$ is included.

For the order $13/25$ comparison, the five exact auxiliary certificates,
the ten polynomial kernel-positivity conditions, the Hellinger scalar tail
inequality, and the fifteen rational-power pair charts are treated
separately; their verification status and reproduction instructions are
recorded in the accompanying report. The external Hellinger contraction
inequality is not a computational consequence of the supplied code.

To rerun the checks for the earlier correlation range and the direct $13/25$ argument, run the following command from the \texttt{legacy} directory of the source package.
\begin{verbatim}
python3 verify_all.py all --jobs 3
\end{verbatim}
This command requires Python 3.10 or later, SymPy, and a C++17 compiler
supporting the checked binary80 long-double format. An unresolved region
or interrupted program is not a certificate. Elementary polynomial
identities and rational interval unions are proved algebraically and do
not require numerical verification.

\paragraph{High-correlation certificates.} For the additional high-correlation interval, run the following command in the package root with Python 3.10 or later, NumPy, SymPy and assertions enabled.
\begin{verbatim}
python3 verify_symmetric_half_order.py
\end{verbatim} The two noise intervals are $[0,23/10000]$ and $[23/10000,29/4000]$. At $p=0$ the finite-dimensional program checks the continuous extensions of the normalized costs in \eqref{high:eq:base}; the theorem at $p=0$ follows directly from Booleanity. On a normalized interval the $i$th degree-$d$ Bernstein coefficient of $\sum_j c_j t^j$ is $\sum_{j=0}^i c_j\binom ij/\binom dj$. Apply the formula in each variable. Midpoint subdivision replaces adjacent coefficients by averages. The generator, profile concavity, and endpoint closure use the same exact Bernstein conversion and subdivision. Common positive factors clear all denominators. Nonnegativity of every coefficient on a leaf proves nonnegativity on the entire leaf.

The five-coordinate bounds enclose square roots on a grid of denominator $2^{72}$ by integer square roots. The finite arrays use $M=2^{20}$, round lower bounds downward, and compare the final values with $B$ rounded upward. For each endpoint in \eqref{high:eq:finite}, use $a_I/2^{16}\ge a_s$, $b_I/M\ge b_s$ at the rounded child average, and $g_I/2^{16}\le g_s$. A proposed increment $q/M$ is accepted only if
\[
             q(a_Iq+2^{16}b_I)\le g_I(Mx)^2.
\]
The finite-array acceptance tests fit signed 64-bit integers since $q,Mx\le M$, $b_I\le7M$, $a_I<8\cdot2^{16}$, $g_I<4\cdot2^{16}$, and $15\cdot2^{16}M^2<2^{63}$. Root proposals may use floating point. The endpoint test and final profile comparisons use integers.
\par

\section*{Acknowledgements}

\emph{Generative-AI use disclosure:} 
ChatGPT was used to explore proof strategies, develop and refine mathematical arguments and exposition, and assist in preparing computational verification procedures. Building on the dimension-induction approach developed in \cite{OpenAI}, the authors used ChatGPT to investigate various modifications of the auxiliary kernels and profiles introduced therein, with the aim of proving Conjecture \ref{conj:main}. Through these iterative exchanges, the specific functional forms adopted in this paper were identified and refined. The authors take responsibility for the mathematical arguments and the computational certificates.

\emph{Note:} An earlier version of this work~\cite{YuNearHalf2026}, dated 26 October 2026, is available on \href{https://lei-yu.github.io/}{Lei Yu's homepage}.
It proved the symmetric half-order conjecture for $0\le\rho\le1971/2000=0.9855$ and established the symmetric $\alpha$-stability inequality for all $13/25\le\alpha<1$ and $0\le\rho\le1$.
We completed the proofs in this paper before the preprint by Javanmard, Mirrokni, and Woodruff~\cite{JMW} appeared on arXiv.
%\emph{Funding:} L. Yu was supported by the National Key Research
%and Development Program of China under grant 2023YFA1009604 and the
%NSFC under grant 62101286.

\bibliographystyle{plain}
\bibliography{NoiseStability_references}

\begin{thebibliography}{10}

\bibitem{ABCJN}
V.~Anantharam, A.~Bogdanov, A.~Chakrabarti, T.~S. Jayram, and C.~Nair.
\newblock A conjecture regarding optimality of the dictator function under
  {Hellinger} distance.
\newblock Information Theory and Applications Workshop, February 2017.
\newblock \url{https://staff.ie.cuhk.edu.hk/~cnair/pub/papers/HC/hel-conj.pdf}.

\bibitem{BarnesOzgur}
L.~P. Barnes and A.~{\"O}zg{\"u}r.
\newblock The {Courtade--Kumar} most informative {Boolean} function conjecture
  and a symmetrized {Li--M\'edard} conjecture are equivalent.
\newblock In {\em 2020 IEEE International Symposium on Information Theory
  (ISIT)}, pages 2205--2209, 2020.
\newblock
  \href{https://doi.org/10.1109/ISIT44484.2020.9174063}{doi:10.1109/ISIT44484.2020.9174063}.

\bibitem{Bobkov}
S.~G. Bobkov.
\newblock An isoperimetric inequality on the discrete cube, and an elementary
  proof of the isoperimetric inequality in {Gauss} space.
\newblock {\em The Annals of Probability}, 25(1):206--214, 1997.

\bibitem{Chen}
Z.~Chen, A.~Gohari, A.~Javanmard, H.~Lin, V.~Mirrokni, C.~Nair, and D.~P.
  Woodruff.
\newblock A proof of the most informative {Boolean} function conjecture.
\newblock \href{https://arxiv.org/abs/2609.24931}{arXiv:2609.24931}, 2026.

\bibitem{CN}
Z.~Chen and C.~Nair.
\newblock On the optimality of dictator functions and isoperimetric
  inequalities on {Boolean} hypercubes.
\newblock In {\em Proceedings of the 2024 IEEE International Symposium on
  Information Theory (ISIT)}, pages 3380--3385, 2024.
\newblock
  \href{https://doi.org/10.1109/ISIT57864.2024.10619180}{doi:10.1109/ISIT57864.2024.10619180}.

\bibitem{CK}
T.~A. Courtade and G.~R. Kumar.
\newblock Which {Boolean} functions maximize mutual information on noisy
  inputs?
\newblock {\em IEEE Transactions on Information Theory}, 60(8):4515--4525,
  2014.
\newblock
  \href{https://doi.org/10.1109/TIT.2014.2326877}{doi:10.1109/TIT.2014.2326877}.

\bibitem{DIRX}
P.~Durcik, P.~Ivanisvili, J.~Roos, and X.~Xie.
\newblock Sharp isoperimetric inequalities on the {Hamming} cube {II}: The
  critical exponent.
\newblock \href{https://arxiv.org/abs/2602.20462}{arXiv:2602.20462}, 2026.

\bibitem{JMW}
A.~Javanmard, V.~Mirrokni, and D.~P. Woodruff.
\newblock A proof of the symmetric {$q$}-stability conjecture for {Boolean}
  functions on {$[1/2,9]$}.
\newblock \href{https://arxiv.org/abs/2612.11578}{arXiv:2612.11578}, 2026.

\bibitem{KramerSaglam}
D.~Kramer and M.~Saglam.
\newblock On the most informative {Boolean} function under noise.
\newblock Preprint, September 2026.
\newblock \url{https://mnsaglam.com/papers/courtade-kumar.pdf}.

\bibitem{KT}
V.~K. Ky and T.~Tran.
\newblock Dictators are most informative.
\newblock \href{https://arxiv.org/abs/2609.24184}{arXiv:2609.24184}, 2026.

\bibitem{LiMedard}
J.~Li and M.~M{\'e}dard.
\newblock {Boolean} functions: Noise stability, non-interactive correlation
  distillation, and mutual information.
\newblock {\em IEEE Transactions on Information Theory}, 67(2):778--789, 2021.
\newblock
  \href{https://doi.org/10.1109/TIT.2020.3041028}{doi:10.1109/TIT.2020.3041028}.

\bibitem{MB}
H.~Mahdavifar and A.~Beirami.
\newblock The most informative bit and beyond: A proof of the {Courtade--Kumar}
  conjecture and multibit extensions.
\newblock \href{https://arxiv.org/abs/2609.26444}{arXiv:2609.26444}, 2026.

\bibitem{MOO}
E.~Mossel, R.~O'Donnell, and K.~Oleszkiewicz.
\newblock Noise stability of functions with low influences: Invariance and
  optimality.
\newblock {\em The Annals of Mathematics}, 171(1):295--341, 2010.

\bibitem{ODonnell}
R.~O'Donnell.
\newblock {\em Analysis of {Boolean} Functions}.
\newblock Cambridge University Press, 2014.
\newblock Revised author version,
  \href{https://arxiv.org/abs/2105.10386}{arXiv:2105.10386}.

\bibitem{OpenAI}
{OpenAI}.
\newblock {Hellinger} contraction with arbitrary {Boolean} output bias,
  September 24 2026.

\bibitem{OpenAI2}
{OpenAI}.
\newblock Sharp binary-information contraction on the discrete cube, September
  24 2026.

\bibitem{YuPhi}
L.~Yu.
\newblock On the {$\Phi$}-stability and related conjectures.
\newblock {\em Probability Theory and Related Fields}, 186:1045--1080, 2023.
\newblock
  \href{https://doi.org/10.1007/s00440-023-01209-5}{doi:10.1007/s00440-023-01209-5}.

\bibitem{Yu}
L.~Yu.
\newblock Local optimality of dictator functions with applications to
  {Courtade--Kumar} and {Li--M\'edard} conjectures.
\newblock \href{https://arxiv.org/abs/2410.10147}{arXiv:2410.10147}, 2024.
\newblock Updated manuscript, 2026.

\bibitem{YuNearHalf2026}
L.~Yu.
\newblock {Symmetric Noise Stability on the Hypercube: Near Half-Order}.
\newblock Manuscript, October 26 2026.
\newblock
  \url{https://github.com/lei-yu/lei-yu.github.io/blob/master/NoiseStability-20261026.pdf}.

\end{thebibliography}

\end{document}